\documentclass[manuscript,twocolumn]{aastex7}

\usepackage[utf8]{inputenc}
\usepackage{amsmath}
\usepackage[normalem]{ulem}
\usepackage{graphicx,xcolor}
\usepackage{subcaption}

\begin{document}

\newcommand{\fudesig}{FUOr-Cep 2310+6135}
\newcommand{\objopt}{ZTF 24abjikpo}  
\newcommand{\objir}{WTP 15aaziot}  
\newcommand{\prog}{WISE J231038.80+613517.9} 

\newcommand{\lah}[1]{{\color{brown} #1}}
\newcommand{\lahcomm}[1]{{\color{brown} COMMENT: #1}}
\newcommand*\asc[1]{{\color{blue} AC: #1}}
\newcommand{\pla}[1]{{\color{blue}\ensuremath{***~} #1\ensuremath{~***}}}
\newcommand\done{{\color{purple}\ensuremath{\checkmark~}}}

\submitjournal{AAS Journals}
\received{1 November, 2026}
\revised{11 December, 2026}

\title{FUOr-Cep 2310+6135: A New Young Stellar Object Outburst in Cepheus}

\author{Lynne A. Hillenbrand} 
\affiliation{Department of Astronomy, MC 249-17, California Institute of Technology, Pasadena, CA 91125; USA}
\email{lah@astro.caltech.edu}

\author[0000-0002-9540-853X]{Adolfo S. Carvalho}

\affiliation{Center for Astrophysics, Harvard University, 60 Garden St., Cambridge, MA, 02138, USA}
\email{adolfo.carvalho@cfa.harvard.edu}

\author[0000-0002-8989-0542]{Kishalay De}
\affil{Department of Astronomy, Columbia University, 550 W 120th St. MC 5246, New York, NY 10027; USA}

\email{kd3038@columbia.edu}

\author[0000-0003-2758-159X]{Viraj Karambelkar}
\affil{Department of Astronomy, Columbia University, 550 W 120th St. MC 5246, New York, NY 10027; USA}
\email{vk2588@columbia.edu}

\author{Evan Portnoi}
\affiliation{Department of Astronomy, MC 249-17, California Institute of Technology, Pasadena, CA 91125; USA}
\email{eportnoi@.caltech.edu}

\author[orcid=0000-0001-5200-3973]{D. Aguado}
\affiliation{Instituto de Astrof\'{\i}sica de Canarias,
V\'{\i}a L\'actea, 38205 La Laguna, Tenerife, Spain\\}
\affiliation{Universidad de La Laguna, Departamento de Astrof\'{\i}sica,  38206 La Laguna, Tenerife, Spain \\}
\email{david.aguado@iac.es}

\author[0000-0003-2451-5482]{Russ R. Laher}
\affiliation{IPAC, California Institute of Technology, 1200 E. California Blvd, Pasadena, CA 91125; USA}
\email{laher@ipac.caltech.edu}

\author[0000-0001-5668-3507]{Steven L. Groom}
\affiliation{IPAC, California Institute of Technology, 1200 E. California Blvd, Pasadena, CA 91125; USA}
\email{sgroom@caltech.edu}

\author[0000-0002-0387-370X]{Reed Riddle}
\affiliation{Caltech Optical Observatories, California Institute of Technology, Pasadena, CA 91125; USA}
\email{riddle@caltech.edu}

\author[0000-0002-5884-7867]{Richard Dekany}
\affiliation{Caltech Optical Observatories, California Institute of Technology, Pasadena, CA  91125; USA}
\email{rgd@astro.caltech.edu}

\begin{abstract}
We present the discovery of an outbursting young stellar object that we associate with the $d\approx 2.4$ kpc molecular clouds towards Cepheus.  The source was observed in mid-infrared NEOWISE data to begin a distinct and sustained brightening in 2020.  By late 2024 the source was also detectable in near-infrared Gattini and optical ZTF and ATLAS data sets.  Lightcurve peak occurred in February of 2025, and the source is now in the high plateau phase of its outburst evolution.  Follow-up
    spectroscopy at optical and near-infrared wavelengths shows a multi-temperature spectrum, with an F-type photosphere exhibited in the optical and an early M-type photosphere shown in the near-infrared.  Also {apparent} are strong wind signatures in $H\alpha$, the \ion{Ca}{2} triplet, and \ion{He}{1} 10830 {along with blueshifted asymmetries in several other absorption species.} Based on the multiwavelength lightcurves and the in-outburst 0.3-2.5 $\mu$m spectrophotometry, we
    confirm the object as an FU Ori outburst event, herein designated as FUOr-Cep 2310+6135 {and V1298 Cep}.  We model the source in the framework of a self-luminous accretion disk, finding that a significant scattered light component is also required in order to reproduce the blue optical range of the spectral energy distribution.  Resulting model parameters are: disk accretion rate $\dot{M} = 10^{-3.94}$ $M_\odot$ yr$^{-1}$, central stellar mass $M_* = 0.35 \ M_\odot$, inner disk (stellar) radius $R_\mathrm{inner} = 2.2 \ R_\odot$, disk inclination $i=65$ deg, and line-of-sight source extinction $A_V=14.4$ mag.  The accretion luminosity $L_\mathrm{acc} = 254\ L_\odot$ and  the maximum disk temperature $T_{\rm{max}} = 10,000$ K.  
{The} scattered light component includes scattering fractions log $f_{Mie}=-0.78$ and log $f_{Rayleigh}=-4.8$, along with the extinction to the scattering surface $A_{V}(scat) =4.1$ mag.  \fudesig\ is still early in its outburst and warrants continued photometric and spectrophotometric monitoring as it evolves.
\end{abstract}


\section{Introduction}
\label{sec:intro}

\begin{figure*}[htbp]
\includegraphics[width=0.45\linewidth]{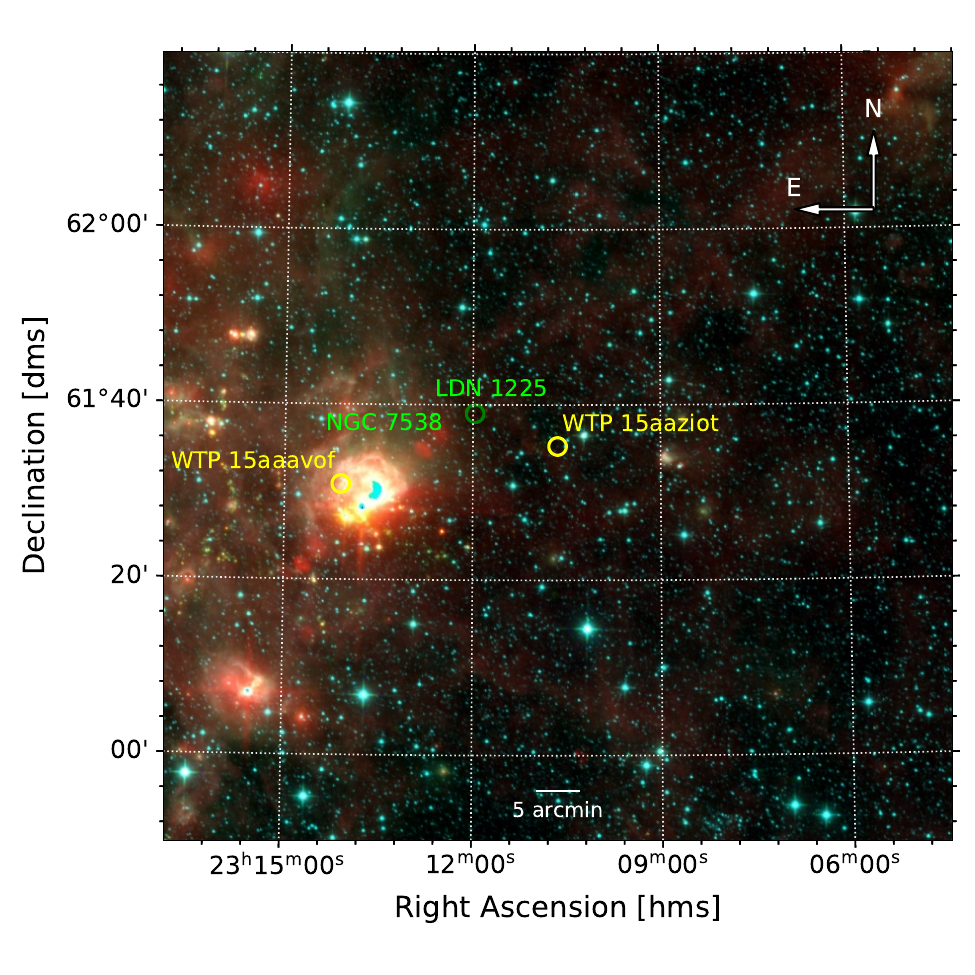}
\includegraphics[width=0.45\linewidth]{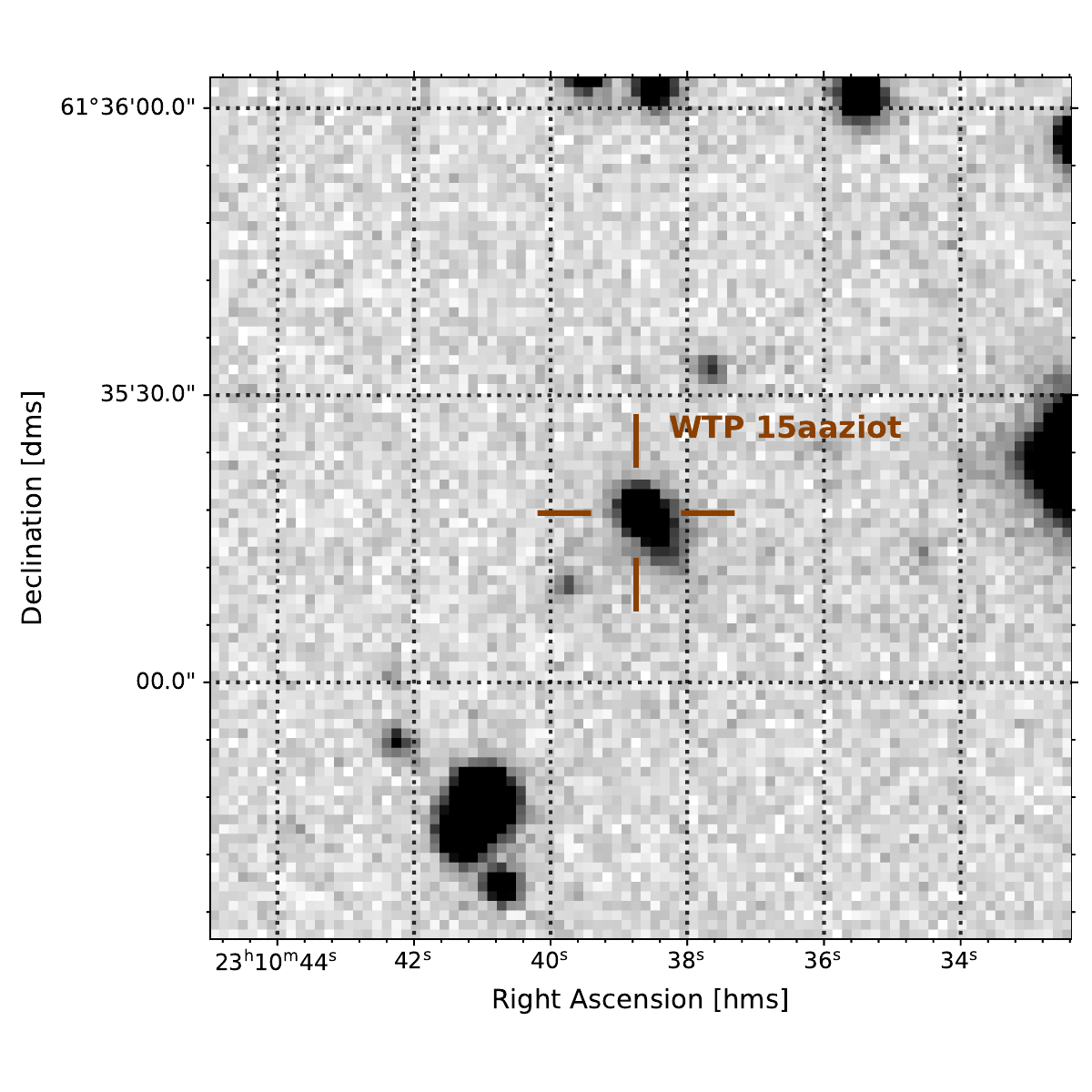}
\caption{Wide-field mid-infrared WISE (3.6 to 22 $\mu$m color) image 
showing the broad environment of the pre-outburst object (left) 
and a zoomed-in optical ZTF (r-band) image of the post-outburst source (right).
Neither the optical point source nor the extended nebulosity to its southwest were present in pre-outburst imaging.
}
\label{fig:image}
\end{figure*}

During star formation and early stellar evolution, the mass accretion rate onto individual protostars is unsteady, 
leading to the ubiquitous photometric and spectroscopic variability 
of young stellar objects (YSOs).
In extreme cases, disk instabilities lead to accretion outbursts that play a crucial role in stellar mass assembly.
\cite{stamatellos2011} provides theoretical motivation and
\cite{fischer2023} provides an observational overview.

The largest amplitude outbursts, known as FU Ori events, involve the inner $\sim$1 au of the disk and are characterized by luminosity increases of 30-300x that last for decades to centuries. 
The dramatic photometric rise of an FU Ori star is accompanied by development of a 
multi-temperature absorption spectrum as the accretion-dominated disk emission 
($T_{max} = 6000-9000$ K) overwhelms the emission from the central star.
FU Oris have accretion rates $\sim 10^{-6}$ to $10^{-4}\ M_\odot$ yr$^{-1}$. 
More common are EX Lup type outbursts, which are more frequent, lower in amplitude, and shorter in duration. 
Their photometric brightenings of 10-30x and months-long duration 
are likely driven by instabilities within the magnetospheric region, i.e. the disk-to-star transition zone. 
The sources exhibit extreme emission line spectra, with a strong continuum and no apparent photospheric absorption.
EX Lups have accretion rates $\sim 10^{-8}$ to $10^{-6}\ M_\odot$ yr$^{-1}$.

YSO outbursts punctuate the ongoing low-level disk accretion 
(typically $\sim 10^{-11}$ to $10^{-8}\ M_\odot$ yr$^{-1}$ for T Tauri stars),
and nicely explain several conundrums in star formation. The issues include
the ``luminosity problem" by which protostars are underluminous 
given their estimated accretion rates, and the mis-match between observed accretion rates, 
accretion times, and measured pre-main sequence stellar masses. 
Also addressed is the distribution of young stellar objects among different 
circumstellar evolutionary states, i.e. the so-called ``Class I, II, III" sequence 
of spectral energy distribution slopes that  roughly correlates with 
decreasing circumstellar-to-stellar luminosity \citep{kenyon1990, fischer2017}.
Finally,  episodic accretion is also a convenient excuse for the surprisingly large
luminosity spreads that are characteristic of essentially all young cluster HR diagrams. 

In this contribution, we report a new recently outbursting YSO, designated as \fudesig. 
{The object has also received the GCVS identifier \citep{samus2017} V1298 Cep.}
The outburst has observed and inferred properties consistent with those of 
the known FU Ori population \citep{oycat}.
The source position is R.A. 23:10:38.75, Decl. +61:35:17.7.

We note that \fudesig\ is a separate outbursting young star from another source that is nearby in projection
but closer to the heart of NGC 7538, and also recently announced as a likely FU Ori star. 
This object was called  WTP 15aaavof in \cite{karambelkar2026} and NGC 7538 MIR in \cite{fang2026}.
Our source is west of WTP 15aaavof (see Figure~\ref{fig:image}), 
and was identified using the same infrastructure as utilized by \cite{karambelkar2026} for WTP 15aaavof.

{In \S2 we provide background on the progenitor object.}
In \S3 we describe the observations upon which our claims of having discovered a new recent FU Ori outburst
are based.  In \S4 we analyze the data and consider the evidence for classification as an FU Ori object.
In \S5 we {present} a model for the outburst spectral energy distribution and the {outburst} absorption line spectrum.
Sections \S6 contains our discussion and summary.

\section{Background on Progenitor Object}

 The progenitor object to the \fudesig\ outburst is cataloged only in the 
 WISE \citep{wright2010} point source catalog AllWISE \citep{cutri2013}, as \prog. 
 It also appears in the Spitzer \citep{werner2004} Enhanced Imaging Products
 source list \citep{seip2020}. Otherwise, there are no other documented photometric measurements at the outburst position.  
 Examination of imaging data from 2MASS \citep{skrutskie2006} shows a likely $K_s$-band detection at the source position
 {but no object is reported in the catalogs \citep{cutri2003,skrutskie2003}}. 
 Both 2MASS and the PanSTARRS $z,y$ bands \citep{chambers2016,flewelling2020} also show a faint non-point source 
 object  located only a few arcsec to the northeast. 
The \fudesig\ outburst progenitor has no other appearances or information in existing astronomical catalogs or literature. 

While an spectral energy distribution can not be constructed for the pre-outburst source, 
we can investigate the source colors. The traditional spectral index $\alpha$ for YSO SEDs
was defined between 2.2 and 25 $\mu$m \citep{wilking1989,greene1994}.
We apply it here, however, given the practicalities of available pre-outburst measurements, 
based on 3.6 $\mu$m (W1) and 22 $\mu$m (W4).
The resulting (non-extinction-corrected) $\alpha=0.3$ indicates a borderline Class I to Flat-Spectrum type source.

In terms of environment, \fudesig\ is located in the eastern part of the greater Cepheus star forming complex 
\citep[see review by][]{kun2008}. The source lies in the southern outskirts of the Cep OB3 region which has
parallax distance d = 0.86 kpc; \citep{kuhn2019}, close to the Galactic plane at $b = 1.0$.  
It is situated between the HII regions Sh 155 to its northwest and Sh 158 to its east, which are about $2^\circ$ apart. 
Sh 155, also known as Cep B has a kinematically determined distance d = 0.84 kpc \citep{foster_brunt2015}.
Sh 158, also known as NGC 7538, has d = 2.44 kpc \citep{foster_brunt2015}.
\fudesig\ is closer in projection to NGC 7538 with only about 21\arcmin\ separation; see Figure~\ref{fig:image}.

To the northeast of \fudesig\ (and northwest of NGC 7538) there is a small dark cloud, LDN 1225, 
that has been well-studied by \cite{eswaraiah2019}.
These authors found d = 0.83 kpc for the cloud at $v_{helio} = -11.2$ kms$^{-1}$ 
but they also present evidence for a more distant cloud at $v_{helio} = -54.5$ kms$^{-1}$, 
the same velocity as NGC 7538. 
Bayestar \citep{green2019} dust extinction maps show extinction jumps along the line of sight 
to our source at similar distances, 
namely 0.85 kpc (to $A_V \approx 1.2$ mag) and 2.5 kpc (to $A_V \approx 4.4$ mag); 
there is an additional smaller extinction jump at intermediate distance 1.8 kpc (reaching $A_V \approx 1.7$ mag).

For our analysis, we adopt the further distance of 2.4 kpc to \fudesig. 
This choice is confirmed by the large negative radial velocity in our optical high dispersion spectra,
described below, which exactly matches the \cite{eswaraiah2019} velocity for the more distant cloud.

\section{Outburst Identification and Follow-up Observations}

The large-amplitude change in \fudesig\ was initially identified based on the combined 
photometric data from WISE (2010) and NEOWISE (2014-2024; \citealt{mainzer2011,cutri2015}). 
We employed an image-subtraction pipeline \citep{zackay2016,de2020} 
that uses the unWISE data products \citep{lang2014,meisner2018} 
resulting from coaddition of WISE and NEOWISE image sets that were taken near in time. 
{The WTP (WISE Transient Pipeline) infrastructure is fully described in \cite{wtp}.  Our}
mid-infrared brightening event was designated as \objir,
with the source exhibiting a shallow upward slope starting around MJD=58250 d
and transitioning to a steeper slope around MJD=59200 d.

Separately, \fudesig\ began issuing alerts \citep{ztf_alerts} in the ZTF survey \citep{ztf_overview,ztf_science} 
when imaging observations \citep{ztf_observations} revealed that it had become optically visible above 21st mag, around MJD=60550 d. 
The optical brightening event was designated in the ZTF data processing pipeline \citep{ztf_data} as \objopt\
and stored in a target management system \citep{ztf_skyportal}.
Concurrent with the optical appearance of the point source 
is the appearance of an extended nebula to the southeast of \fudesig,  illustrated in Figure~\ref{fig:image}.

\begin{figure}
\includegraphics[width=\linewidth]{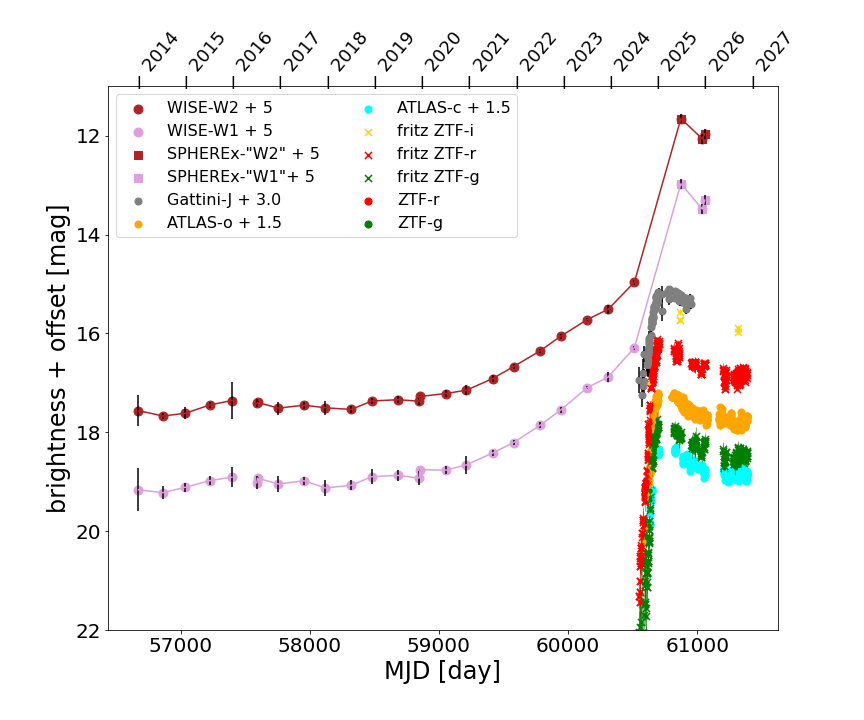}
\\
\includegraphics[width=\linewidth]{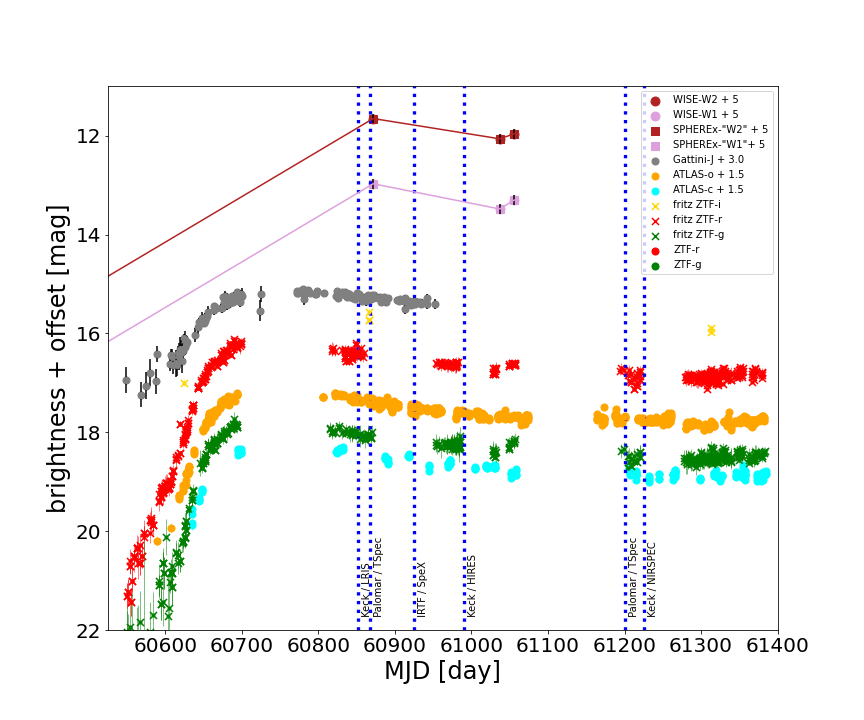}
\\
\includegraphics[width=\linewidth]{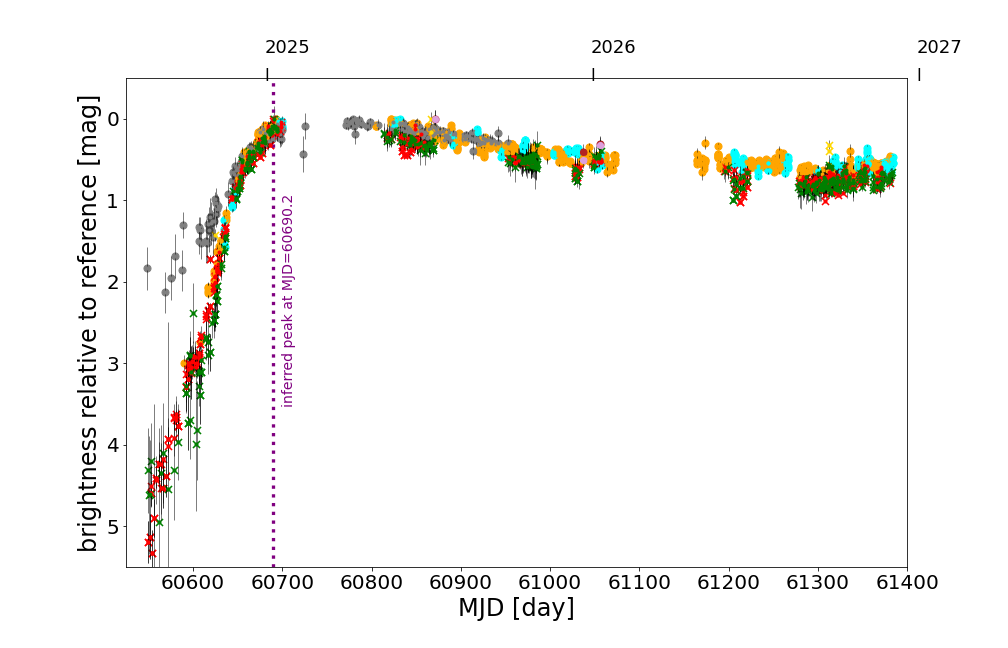}
\caption{
Top: Multi-wavelength lightcurves of \fudesig. 
ZTF measurements are plotted as is, 
with other bands offset fainter by the values provided in the legend, to facilitate comparison.
The mid-infrared NEOWISE lightcurves capture the long-term rise, but then terminate due to end-of-mission.
The near-infrared Gattini and optical ZTF and ATLAS lightcurves 
are well-sampled in the approach to peak brightness and subsequent high plateau phase.
Middle: Expansion highlighting the optical and near-infrared lightcurves with
dates of our spectroscopic observations indicated by vertical lines. 
Bottom: Lightcurves normalized to the inferred photometric peak as indicated by the vertical line.
The source appears to brighten in J-band (gray) earlier than in the optical bands.
}
\label{fig:lc}
\end{figure}

The source is also visible in survey data from ATLAS \citep{atlas} and from Gattini \citep{de2020}.
All time series photometry is shown in { Figure~\ref{fig:lc}.} 

We obtained follow-up optical spectroscopy with Keck I and LRIS \citep{oke1995,rockosi2010}
on 2025-06-26 UT.  The blue side used the 400/3400 grism  and the red side the 400/8500 grating  
to realize $\sim$7~\AA\ resolution over the 3100-9800 \AA\ spectral range
(minus a gap from 5600-5700~\AA\ caused by the dichroic). 
The spectra were reduced using the PypeIt package \citep{prochaska2020}, 
with resulting signal-to-noise  ranging from  $\sim$5 at 4000~\AA\ to $\sim$90 at 9200 \AA.

We obtained follow-up near-infrared spectroscopy with Palomar 
and its version \citep{herter2008} of the TripleSpec (TSPEC) instrument concept \citep{wilson2004}
which achieves $R\approx 2700$ covering the $YJHK$ atmospheric windows.
The spectral images were taken on 2025-07-11 UT and 
were processed through spectral extraction and calibration using the PypeIt pipeline
\citep{prochaska2020}.

A second near-infrared spectrum was obtained with IRTF and SpeX \citep{rayner2003}  
on 2025-09-07 UT.  The SXD grating and 0.8" slit provide 
$R\approx750$ spectra over $0.7-2.5~\mu$m. This spectrum has both broader wavelength coverage
and better atmospheric transmision than the Palomar/TSPEC spectrum.
The $Spextool$ package \citep{cushing2004} was used to reduce the images and extract the spectra,
with the $XTellCor$ package \citep{vacca2003} used for telluric correction and flux calibration.
This resulted in SNR$\approx115$ at the red end of J-band, 155 in the middle of H-band, and 
145 in the middle of the K-band.
Due to better telluric correction and higher signal-to-noise than the Palomar data, 
we adopt this spectrum for our analysis.

We obtained optical spectroscopy at high dispersion ($R\approx 37,500$)
with Keck I and HIRES \citep{vogt1994} on 2025-11-11 UT. 
During data acquisition, scattered light could be seen in guider images extending to the south-southeast of the point source.
The {spectral images} were reduced using 
the MAKEE package\footnote{\url{https://astro.caltech.edu/~tb/makee/}} written by T. Barlow.
The spectral coverage is limited by the use of a GG-475 filter, which leads to 
data acquisition only over $\sim$ 5050-8100~\AA\ for these observations
rather than the full 4200~\AA\ spectral range of the instrument.
Measured signal-to-noise values are 16 around 5600 \AA, 26 around 7100 \AA, and 38 around 7750 \AA.

A third near-infrared spectrum was obtained with Palomar/TSPEC on 2026-06-09 UT 
and has better quality than the first Palomar/TSPEC spectrum, 
but not as high SNR or as good telluric correction as the IRTF/SpeX spectrum.

We also observed the source with Keck II and NIRSPEC on 2026-07-25 to obtain a high resolution ($R \sim 20000$) $H$ band spectrum of the source. The spectrum was obtained in a standard ABBA nod pattern. The individual exposures were calibrated, extracted, and co-added using the \texttt{PypeIt} package. A telluric model was computed from the spectrum of an A0V standard star and used to correct the science exposures following \citep{CarvalhoPypeIt2024RNAAS}.

Finally, we extracted the $R\approx 35-130$, $\lambda = 0.75-5.0~\mu$m spectrophotometry available from the SPHEREx mission \citep{bock2026} using aperture photometry with the \texttt{PhotUtils} package \citep{bradley2026_photutils}. We adopted a 2 pixel aperture radius ($12''$) to ensure we captured all of the scattered light emission from the source and performed annular background subtraction with an inner radius of 2 pixels and outer radius of 3 pixels. 

The data were taken over a range of observations dates at the different wavelengths, with each spectrum spanning approximately $14-25$ days. While this contributes some scatter in adjacent points, the source does not vary significantly on these timescales. We integrated the spectrophotometry over the $W1, W2$ filter profiles to produce synthetic photometric measurements at three different epochs.

\section{Analysis of Outburst Lightcurves and Spectroscopy}

\subsection{Lightcurves}

\begin{figure}[!t]
\includegraphics[width=0.495\linewidth]{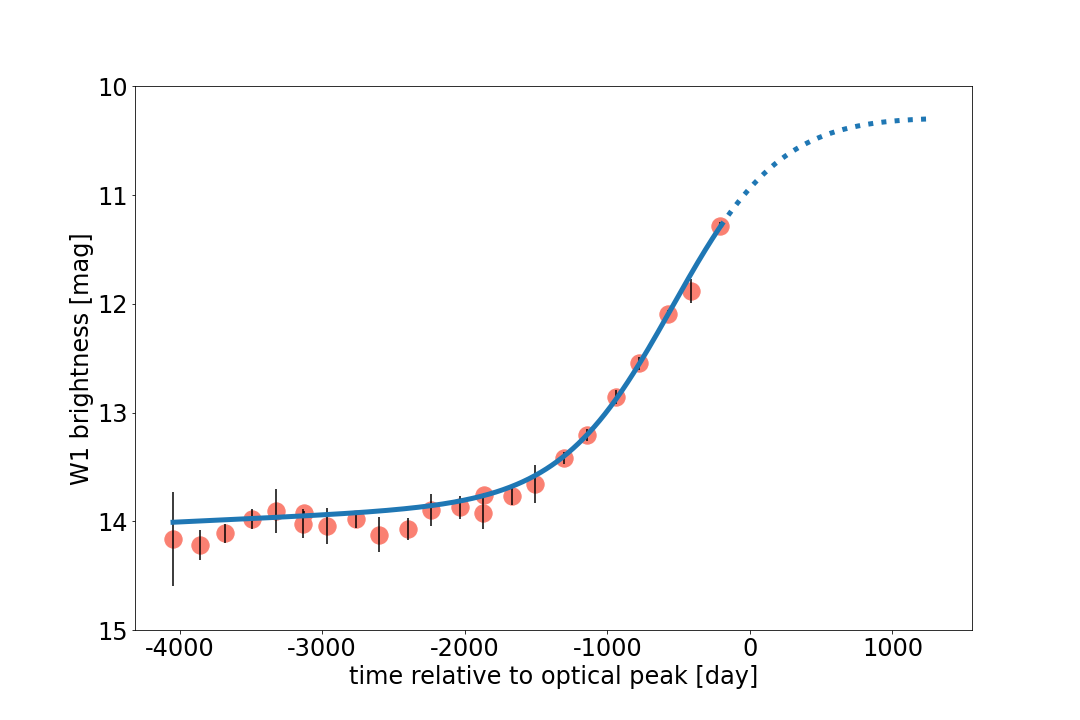}
\includegraphics[width=0.495\linewidth]{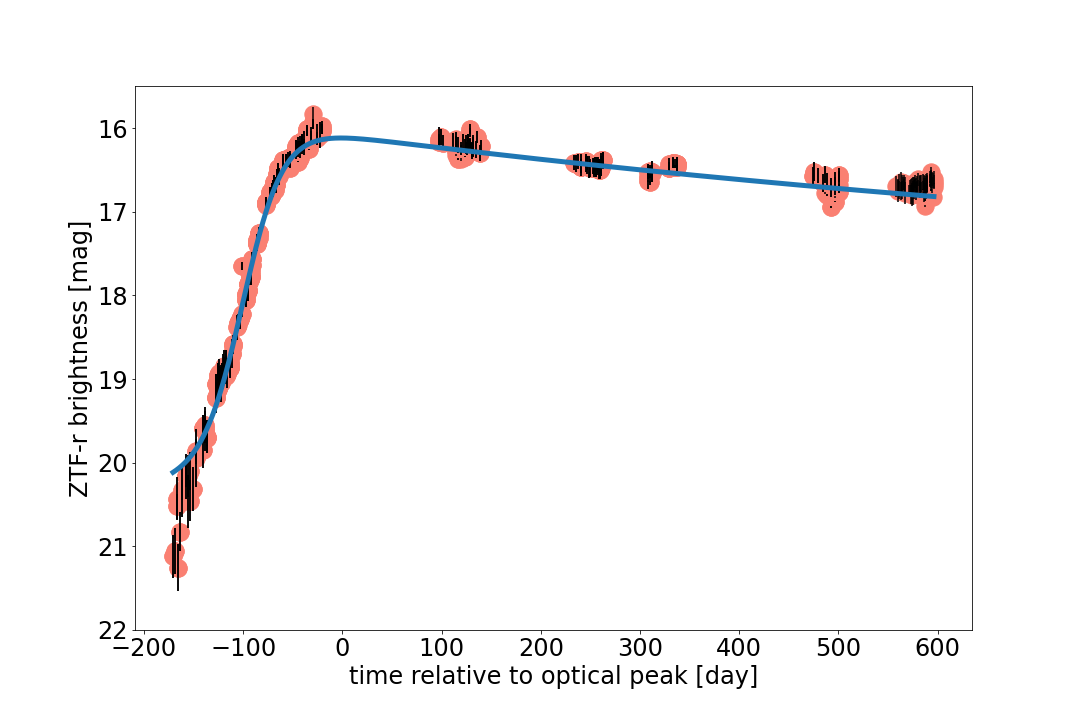}
\caption{
Hyperbolic tangent functions independently fit to the NEOWISE $W1$ (left) and ZTF $r$ (right) lightcurves; 
see text for parameters.  The abscissa is referenced to the \textit{modelled} optical lightcurve peak 
at MJD$=60720$ d, which is about 30 days after the \textit{empirically inferred} lightcurve peak
around MJD=60690.2 d.
(Figure~\ref{fig:lc}). 
}
\label{fig:lcfit}
\end{figure}

\subsubsection{Empirical Characterization}

Table~\ref{tab:properties} provides the minimum lightcurve amplitudes in the $g,r,J,W1,W2$ bands.
In the optical and near-infrared, we do not observe the lightcurve faint state.
In the mid-infrared, we do not observe the lightcurve peak.

The ZTF r-band lightcurve (Figure~\ref{fig:lc}) is the most densely sampled,
and is observed to rise about 4.9 mag over about 170 days.
The faint-state is undetected though, so the true amplitude could be larger, and the rise time scale longer.  
All of the ZTF ($g,r$), ATLAS ($c,o$), and Gattini ($J$) lightcurve data 
appear to have about the same shape throughout the steep brightening, the peak, and the plateau phases.
There is some indication, however, that the $J$-band rise was to peak was somewhat shallower
than the optical bands.

Peak brightness appears to have occurred around MJD$\approx 60690.2$ d, in early February of 2025
which was near the end of the seasonal availability of \fudesig\ for observations. 
The inferred brightnesses at this time were $g=17.7$, $c=16.9$, $r=16.1$, $o=15.8$, $J=12.1$ mag.  
It is possible that the true peak may be slightly later and brighter than the empirical peak brightnesses. 

Regarding optical color, the brightening may have been accompanied by a bluing in $g-r$.  
Early on, the color scatters around  $g-r=2.0\pm0.2$ mag.  
After MJD=60650, which is several months before lightcurve peak,
the colors settle to a steady $g-r=1.65$ mag or bluer by about -0.3 to -0.4 mag.

In the mid-infrared,  NEOWISE misses the peak and the plateau/decline phases, 
due to the end of the mission. However,  SPHEREx detects the outburst source 
during its early decline phase, with 3 epochs of broad spectrophotometric coverage.

The NEOWISE lightcurve (Figure~\ref{fig:lc}) measures the faint state brightness
well, and the early rise phase when the source is not yet visible either optically or in the near-infrared. 
A combined Spitzer $+$ WISE $+$ NEOWISE lightcurve (not presented)
shows consistent quiescent brightness between about 2005 and 2018, 
with some variability at the 0.5 mag level (peak-to-peak).
\fudesig\ began a sustained but shallow brightening around $MJD=58250$ d (late 2018),  
that transitioned to a steeper brightening begining around $MJD=59200$ d (late 2020).  
There was an overall brightness increase of $>2.5$ mag over $>4$ yr, which are 
lower limits since the NEOWISE mission ceased operation prior to lightcurve peak. 
The SPHEREx measurements (Figure~\ref{fig:lc}) however, which are all post-peak, 
indicate that the mid-infrared  brightness increase must have been around 
6.1 mag in $W1$ and 5.6 mag in $W2$.

Regarding mid-infrared color, the brightening is initially colorless within the errors, 
but by around $MJD\approx 60050$ in 2023 (after about 1.5 mag of flux increase) 
the color curve turns bluer by $\Delta (W1-W2) = -0.2$ mag.  
The post-peak SPHEREx colors are consistent with the last several pre-peak NEOWISE colors.
The bluing is much flatter than the expectations from a reduction in interstellar extinction, 
with a linear fit yielding  $\Delta (W1-W2)/\Delta W1 = 0.074\pm0.006$.

\subsubsection{Function Fitting}

As noted above, we do not sample the full lightcurve from quiescence to peak in any single photometric band.
It is thus not straightforward to measure the full rise amplitude or full rise time.
However, we can characterize the lightcurve amplitudes and time scales using function fitting.

Following \cite{hillenbrand2025}, we adopt a hyperbolic tangent function to fit the lightcurves, 
in order to match both the shallower and subsequent steeper rise phases, as well as the peak
and post-peak evolution. The specific functional form we adopt is one that
we have found to adequately reproduce many YSO outburst lightcurves: 
$$a~\mathrm{tanh}((t - b) / c) \times e^{-(t - b) / d} + f $$ 
where $t$ represents time in days, either absolute MJD or days relative to the lightcurve peak.  
The $a$ parameter is a scaling factor, while $f$ is an offset, both in magnitudes.
The $b$ parameter is in days and characterizes the transition from a shallow rise to a steeper rise 
in the lightcurve.  The $c$ parameters characterizes the timescale of the rise while
the $d$ parameter characterizes the timescale of the decay.

A fit to the NEOWISE W1 lightcurve of \fudesig\ is shown in Figure~\ref{fig:lcfit} (left panel) 
and has $\chi^2=0.96$.  However,  
this fit peaks in April of 2027, some 1000 days after the last observed NEOWISE data point, 
whereas the observed optical lightcurves peak only about 200 days later than the last NEOWISE measurement. 
The SPHEREx data points are all post-peak.
Unfortunately, the steep approach to lightcurve peak is unobserved in the mid-infrared, 
which precludes accurate function fitting. 

The same hyperbolic tangent function fit to the ZTF r-band lightcurve 
is shown in Figure~\ref{fig:lcfit} (right panel). 
Its parameters are:
$a$= -2.11;
$b$= 60620.50 (MJD);
$c$= 40.89;
$d$= 1359.44;
$f$= 18.22,
with $\chi^2=9.9$.  The region around the lightcurve peak is well-fit. 
The large $\chi^2$ value is driven mainly by the mismatch to the steepness of the early rise, 
where there is little or no observational constraint on the faint-state lightcurve 
but the function is looking for a flattening. 
In this fit, peak brightness occurs at MJD=60720 d, about 30 days after the empirically derived
lightcurve peak at around MJD=60690.2 d.
We note however that this value is biased by the last data points available in an observing season
and does not necessarily capture the true lightcurve peak.

Considering both the fits and the visual appearance of the multi-wavelength lightcurves, \fudesig\ 
appears to have been brightening for about four years in the mid-infrared, 
whereas the optical brightening can be constrained only as longer than 5.7 months, with the source
becoming visible in late 2024 already on its steep rise to peak in early 2025. 
It is unknown whether the optical brightening had a similar shallow-rise portion of its lightcurve, or
if the mid-infrared brightening indeed commenced earlier than the optical brightening.  

\begin{figure}[ht] 
    \centering 
    \includegraphics[width=\linewidth,trim=0 105 25 105, clip]{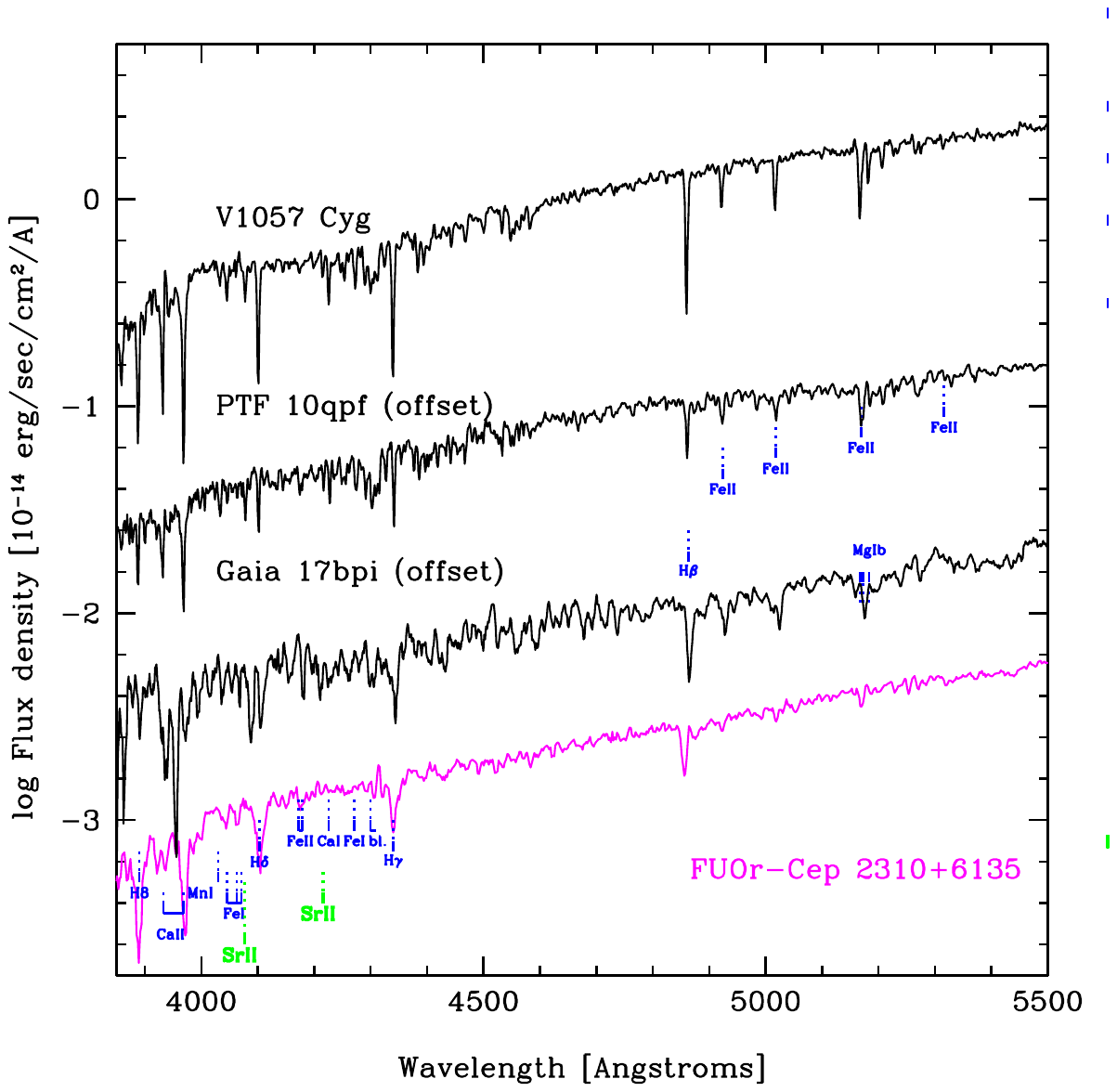} 
    \includegraphics[width=\linewidth]{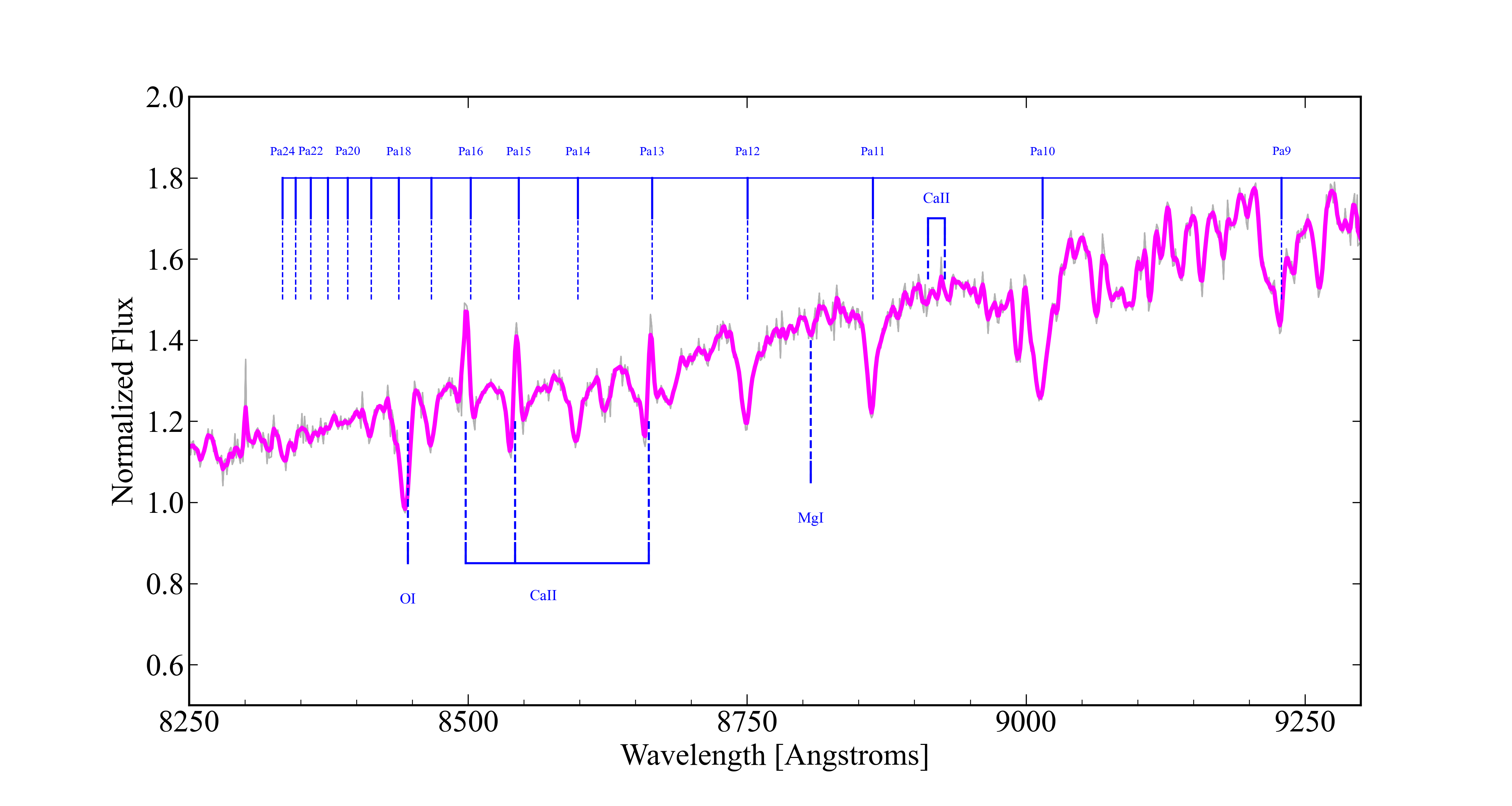} 
    \caption{Blue (top) and red (bottom) regions of the \fudesig\ low-resolution optical spectrum from Keck/LRIS.} 
    \label{fig:optspec} 
\end{figure}

\begin{figure}[ht] 
    \centering 
    \includegraphics[width=\linewidth,trim=0 150 0 25, clip]{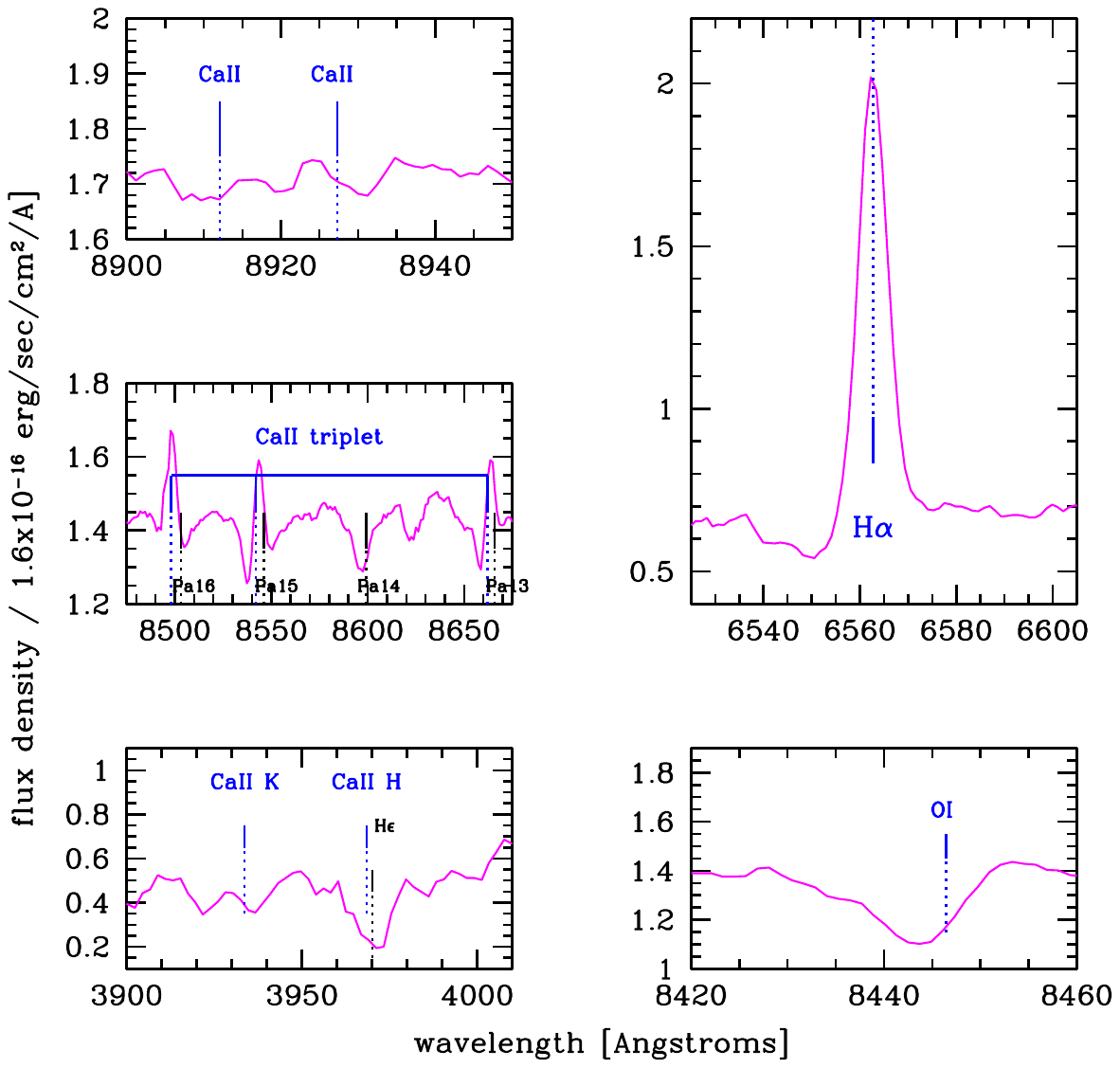} 
    \caption{Several spectral lines that are prominent in the low-resolution optical spectrum from LRIS of \fudesig, but 
    not covered in the higher resolution spectral setting used for HIRES. }
    \label{fig:ca} 
\end{figure}

\subsection{Spectroscopy}

Overall, the optical and near-infrared spectra of \fudesig\ exhibit  
the signatures of multi-temperature absorption and wind that are commonly seen in FUOrs.

\subsubsection{Optical Spectra}

The low-resolution (LRIS) spectrum of \fudesig (Figure~\ref{fig:optspec})
is red, with a spectral shape between 3800-5000 \AA\ that is similar to other well-studied
FUOrs having $A_V = 1.5-3$ mag \citep{carvalho2025_UV}. 

While {$H\alpha$ is in emission (Figure~\ref{fig:ca}),} 
there is prominent Balmer absorption from $H\beta$ all the way up to H10 
as well as upper Paschen series \ion{H}{1} absorption visible up to Pa18 and down to Pa$\epsilon$ in the red (Figure~\ref{fig:optspec}), indicating a relatively hot disk.
The \ion{Ca}{2} K line is much weaker than the combined
\ion{Ca}{2} H $+$ H$\epsilon$ aborption {(Figure~\ref{fig:ca})}, 
consistent with a spectral type earlier than G.  
Yet the optical spectrum also exhibits atomic features that are more suggestive 
of a K type photosphere, such as \ion{Fe}{1} and \ion{Mg}{1}b, and \ion{Ca}{1}.
There is a hint of absorption in the \ion{Ba}{2} line complex around 6497 \AA\ that is confirmed in the HIRES spectrum.
Overall, the spectrum of \fudesig\ can be categorized as a ``mixed" spectral type among FGK.

The LRIS spectrum also shows that several lines have clear blueshifted and broad absorption,
such as in the \ion{Ca}{2} doublet,  the \ion{Na}{1}D doublet, H$\beta$, and Paschen series lines. 
There are outright P Cygni profiles  in both $H\alpha$ and the \ion{Ca}{2} triplet lines  
{(Figure~\ref{fig:ca}).} 
Other strong absorption presents in \ion{O}{1} 7773, 8446 \AA\ and \ion{K}{1} 7699 \AA,
along with weak \ion{Mg}{1} 8805 \AA\ and weak \ion{Ca}{2} 8912, 8927 \AA\ lines, which are hotter.
There is also potential weak [\ion{O}{1}] 6300,6363 \AA\ emission.
All of the aforementioned lines indicate a strong wind/outflow in \fudesig.

\begin{figure*}[ht] 
    \centering 
    \includegraphics[width=0.49\linewidth]{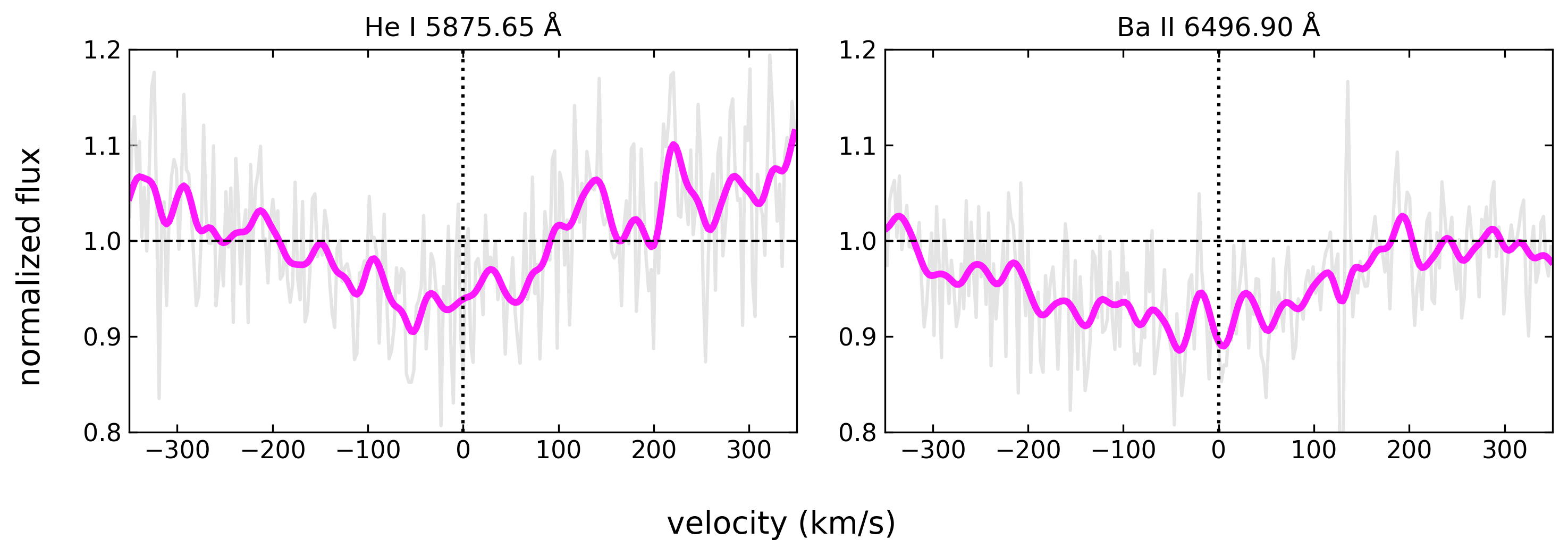} 
    \includegraphics[width=0.49\linewidth]{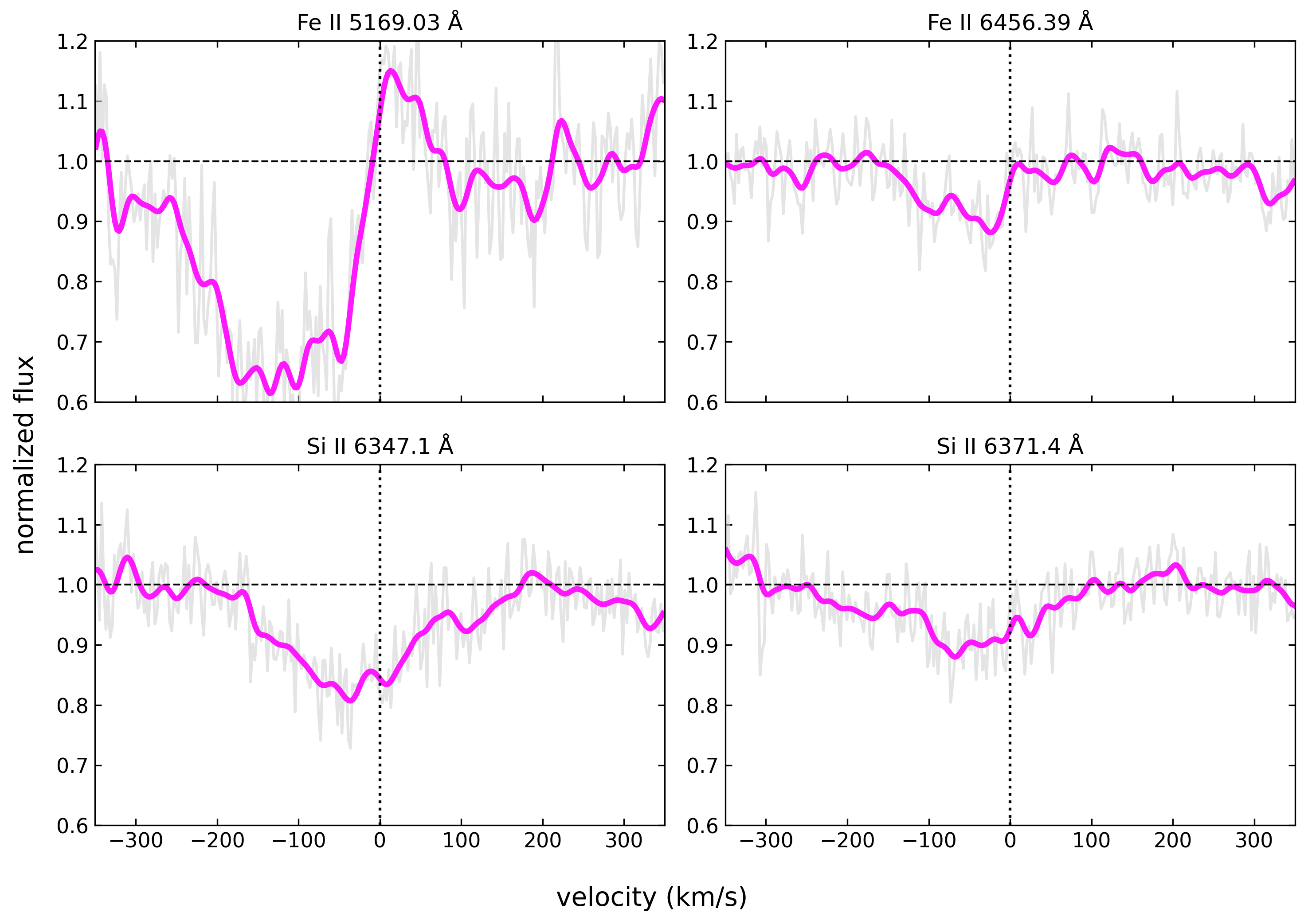} 
    \includegraphics[width=0.245\linewidth]{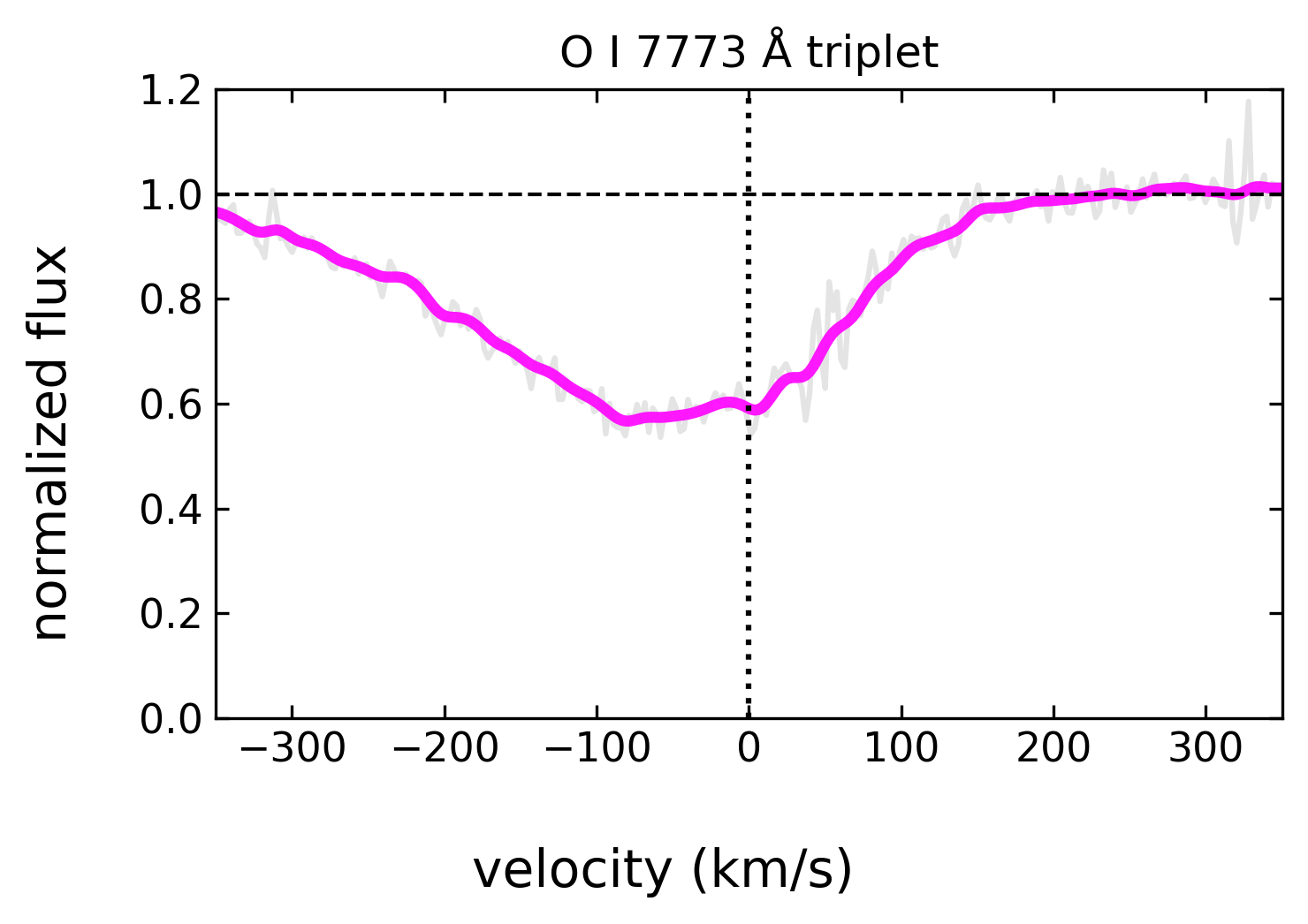} 
    \includegraphics[width=0.245\linewidth]{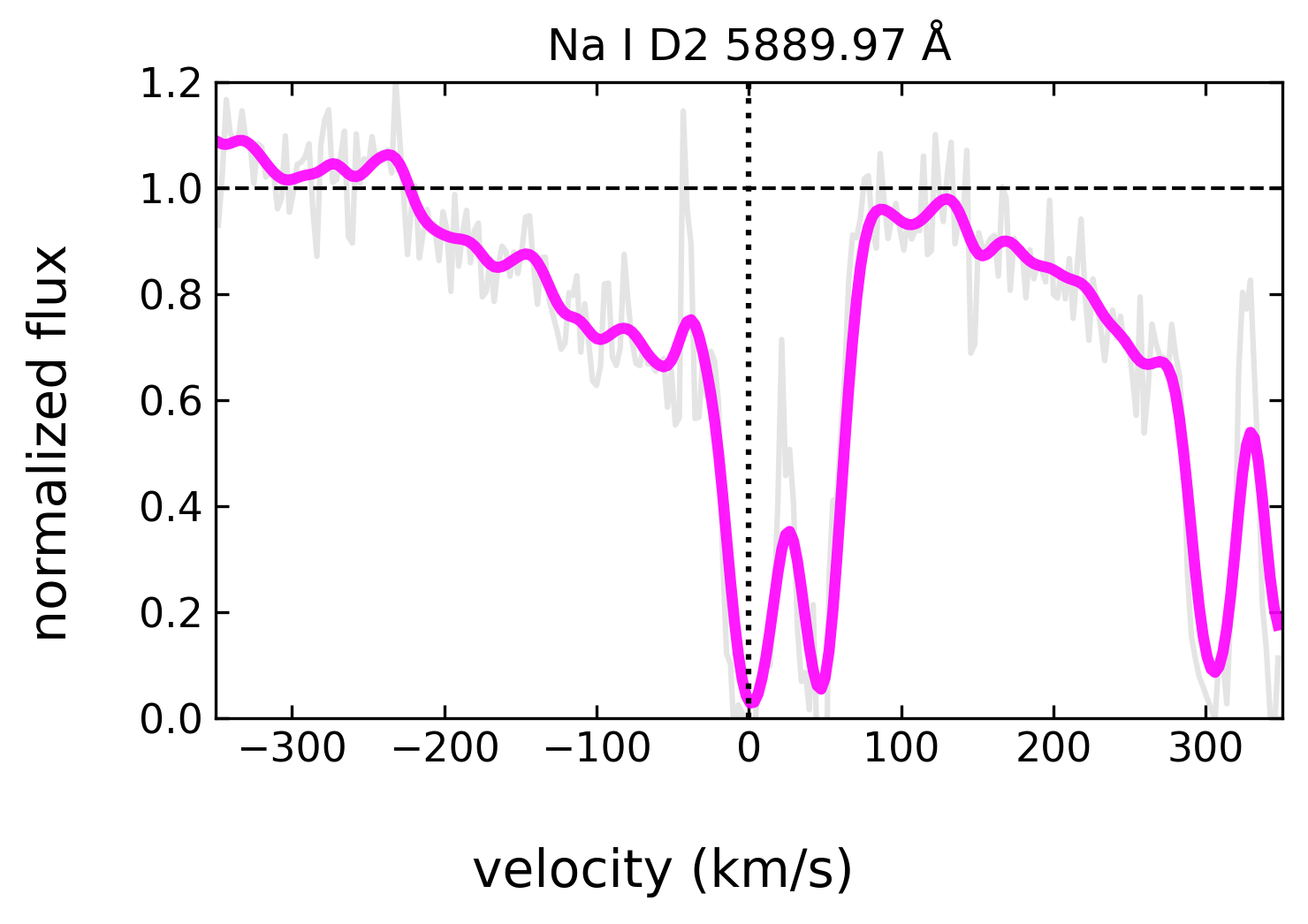} 
    \includegraphics[width=0.49\linewidth]{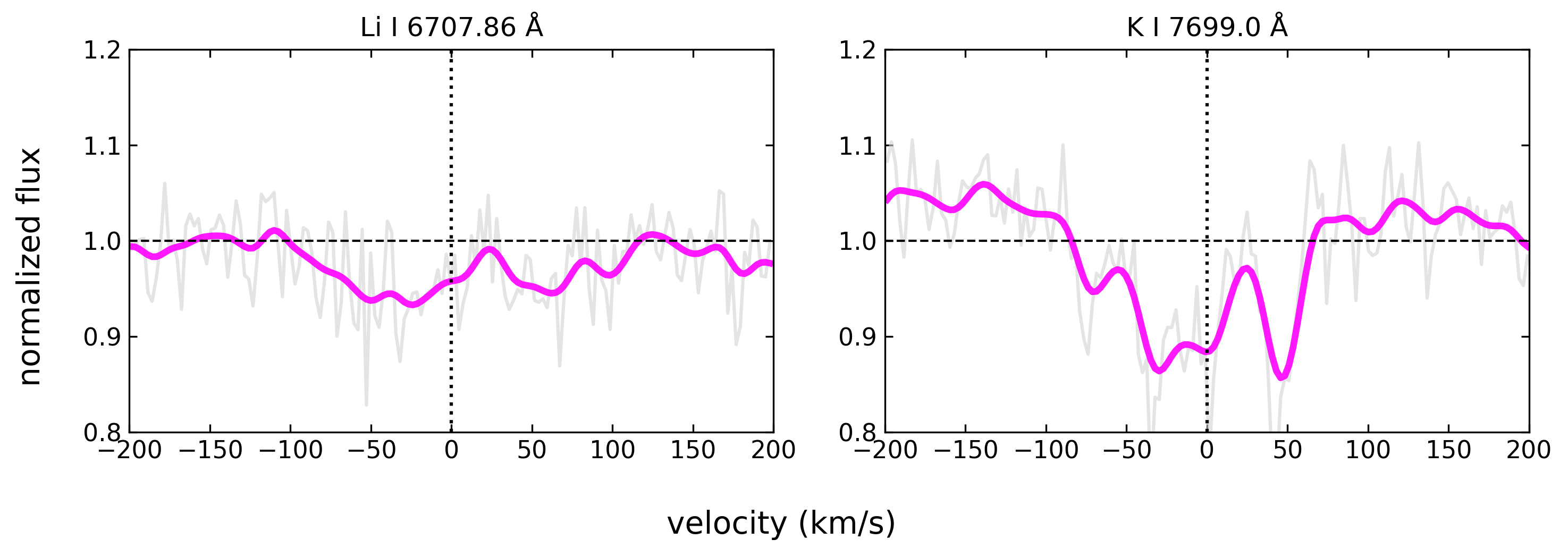} 
    \includegraphics[width=0.245\linewidth]{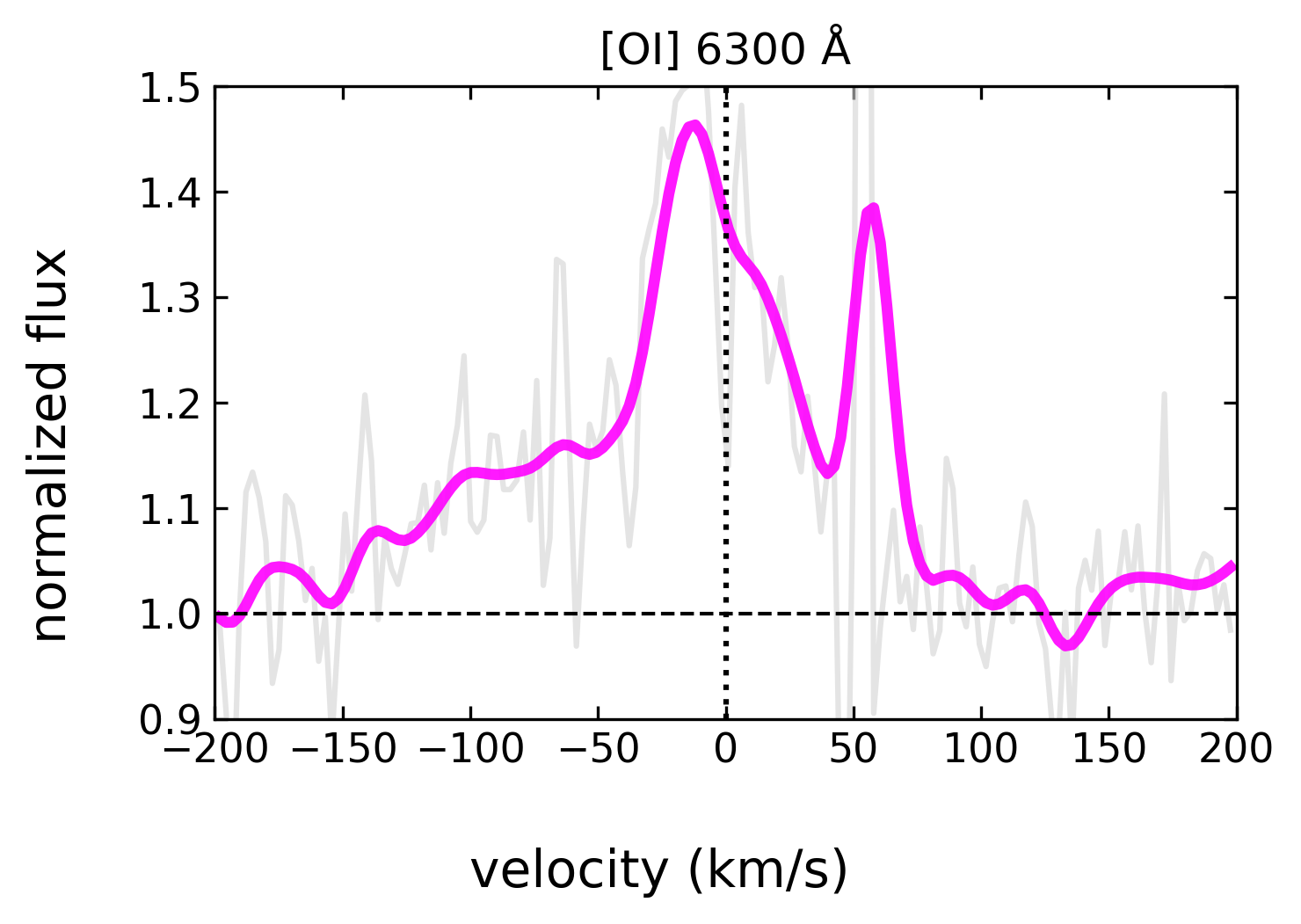} 
    \includegraphics[width=0.245\linewidth]{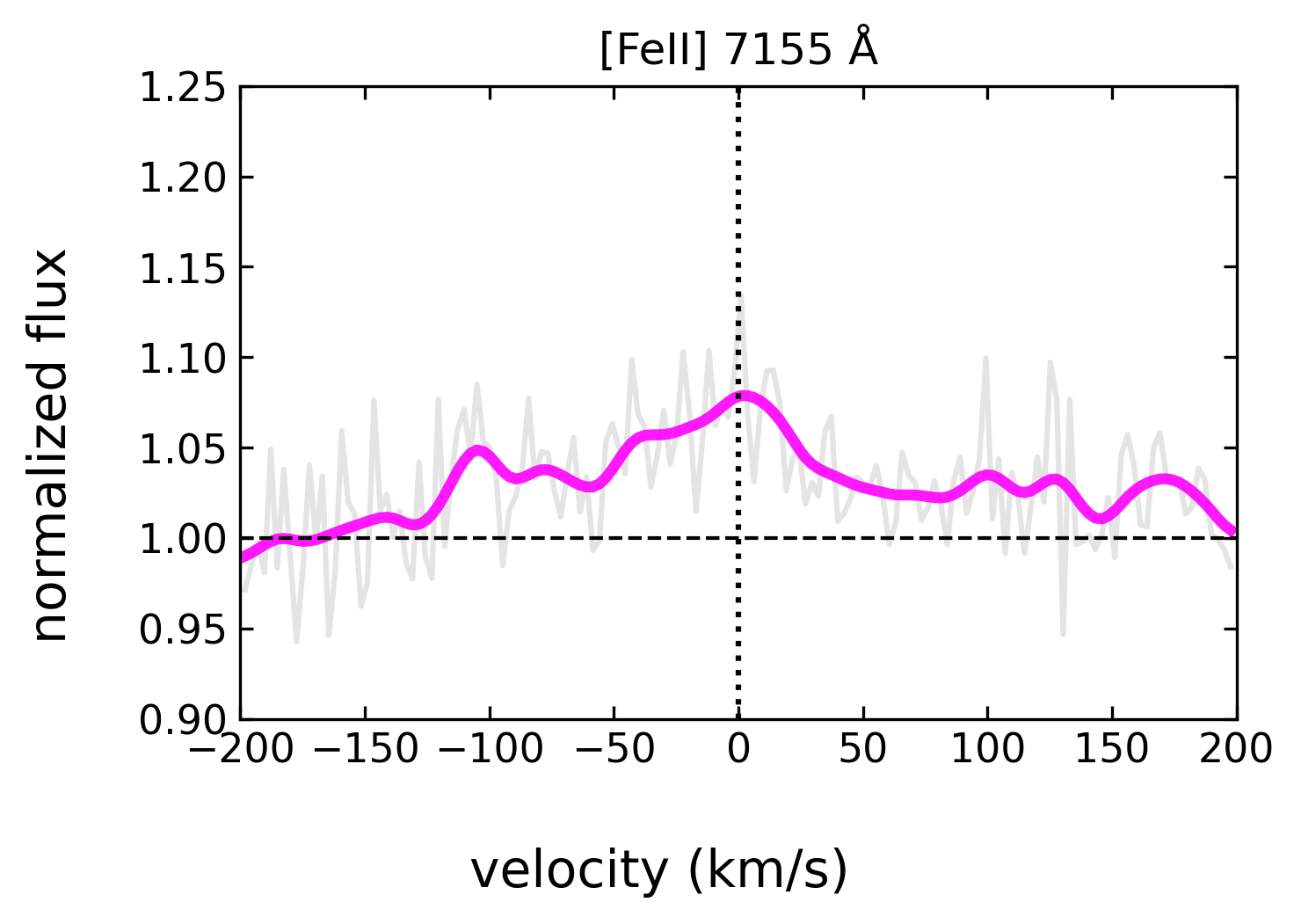} 
    \caption{Line profiles in the \fudesig\ spectrum from Keck/HIRES.  Blueshifted absorption is seen in several features. 
    Weak forbidden-line emission is present.}
    \label{fig:hires} 
\end{figure*}

The high-resolution (HIRES) spectrum shows relatively few features. 
Figure~\ref{fig:hires} illustrates the interesting line profiles. 

Some lines are consistent with expectations for a hot disk
such as weak \ion{He}{1} 5876, weak \ion{Ba}{2} 6497, and strong \ion{O}{1} 7773 triplet, all with widths around 100 km/s. 
Other hot lines show distinct wind signatures, such as \ion{Fe}{2} 5169 which has a P Cygni type profile
with absorption out to about -250 km/s on the blue side,
and \ion{Si}{2} 6347, 6371 and \ion{Fe}{2} 6456 with absorption out to -150 km/s.  
There is also blueshifted absorption in more traditional wind indicators 
including the \ion{Na}{1} D doublet out to -150 km/s, and \ion{K}{1} 7699 out to -100 km/s. 
Additionally, the \ion{Li}{1} 6708 \AA\ line exhibits blueshifted absoption to -100 km/s. 

In terms of emission, Figure \ref{fig:hires} shows the 
weak and narrow [\ion{O}{1}] 6300,6363 emission that was also apparent  at low spectral resolution, 
along with [\ion{Fe}{2}] 7155. 

Notably, \fudesig\ exhibits absorption in the interstellar DIBs bands at 5780 \AA\ ($W_\lambda =  0.316 \AA$) 
and 6283.5 \AA\ ($W_\lambda =  0.474 \AA$).
DIBS may be used to estimate the line-of-sight extinction to the YSO, following \cite{carvalho2022}.
Adopting their derived formula for the 5780 \AA\ line, we find $A_V=2.0\pm0.5$ mag for \fudesig,
roughly consistent with the slope of the optical spectrum.  However, this $A_V$ value is lower than 
that required for the scattered light component in the accretion disk model described in \S~\ref{sec:model}.

A final and important piece of information is available from
cross correlation of the HIRES spectrum with a broadened accretion disk model.
This reveals a systemic velocity for \fudesig\ of $v_{heliocentric} = -55$ km/s,
confirming the ``far distance" of 2.4 kpc for the source.

\subsubsection{Near-Infrared Spectrum}

{At low spectral resolution,}
we have three (Y)JHK spectra taken over 11 months. 
During this time period, the source lightcurve  was declining, but only slowly.  
There are no significant changes in spectral features among the three epochs. 

\begin{figure}[ht] 
    \centering 
    \includegraphics[width=\linewidth]{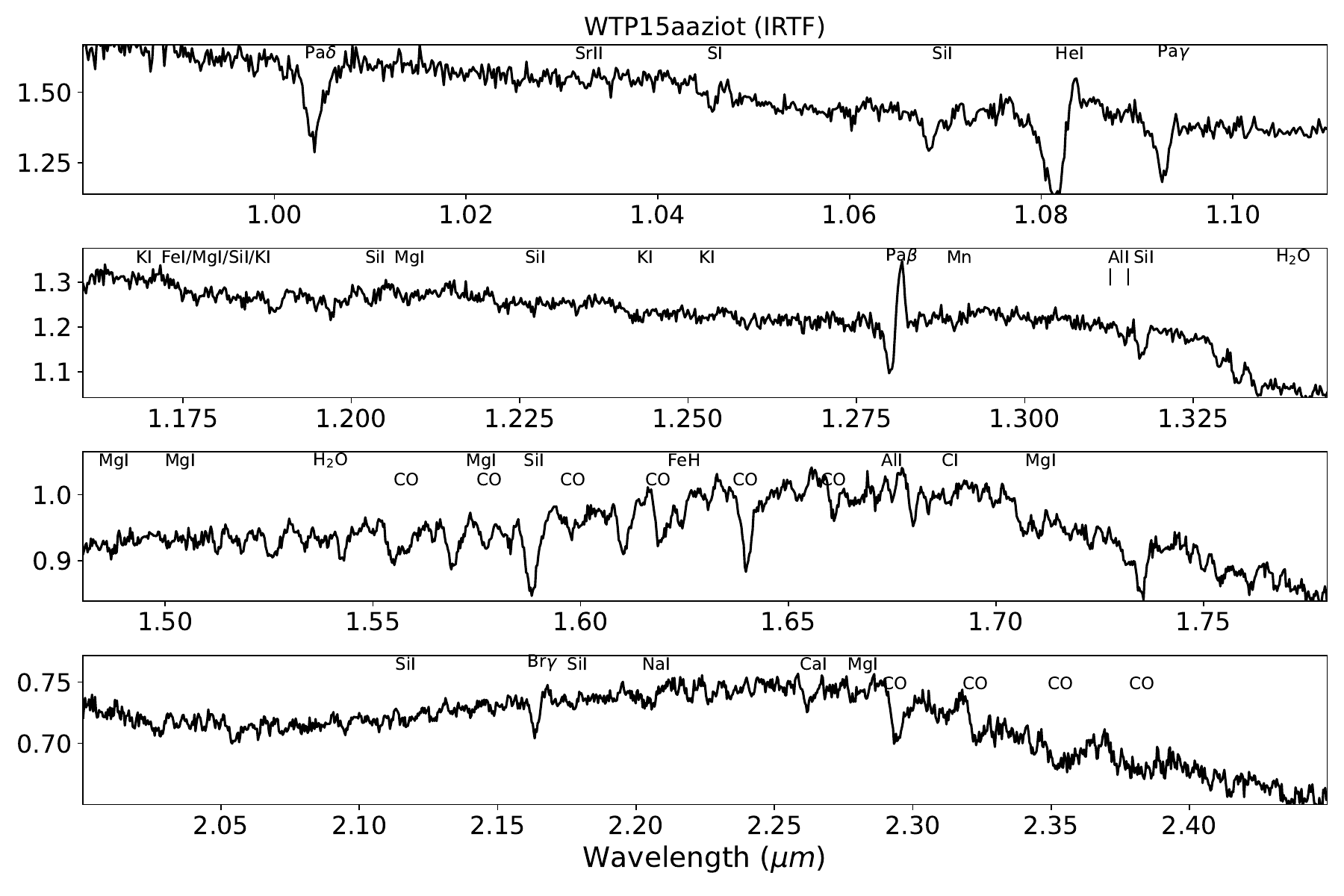} 
    \includegraphics[width=1.1\linewidth]{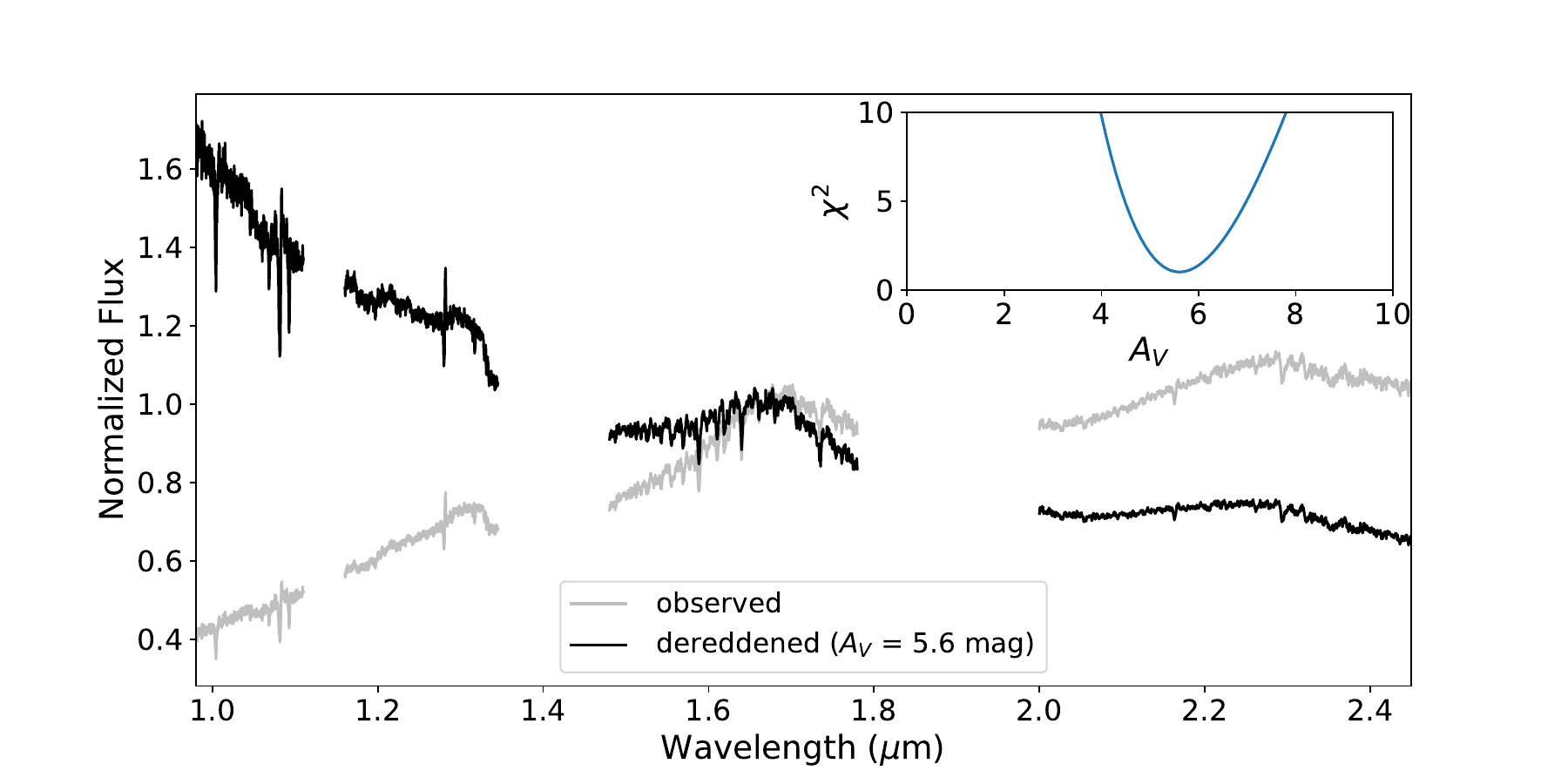} 
    \caption{
    Top panels highlight spectral features commonly seen in FUOr sources in the dereddened spectrum of \fudesig.
    Bottom panel shows the observed (gray) and de-reddened (black) spectrum along with
    the $\chi^2$ curve for the fitted extinction, $A_V$.
   } 
    \label{fig:irspec} 
\end{figure}

\begin{figure}[ht] 
    \centering 
    \includegraphics[width=0.8\linewidth]{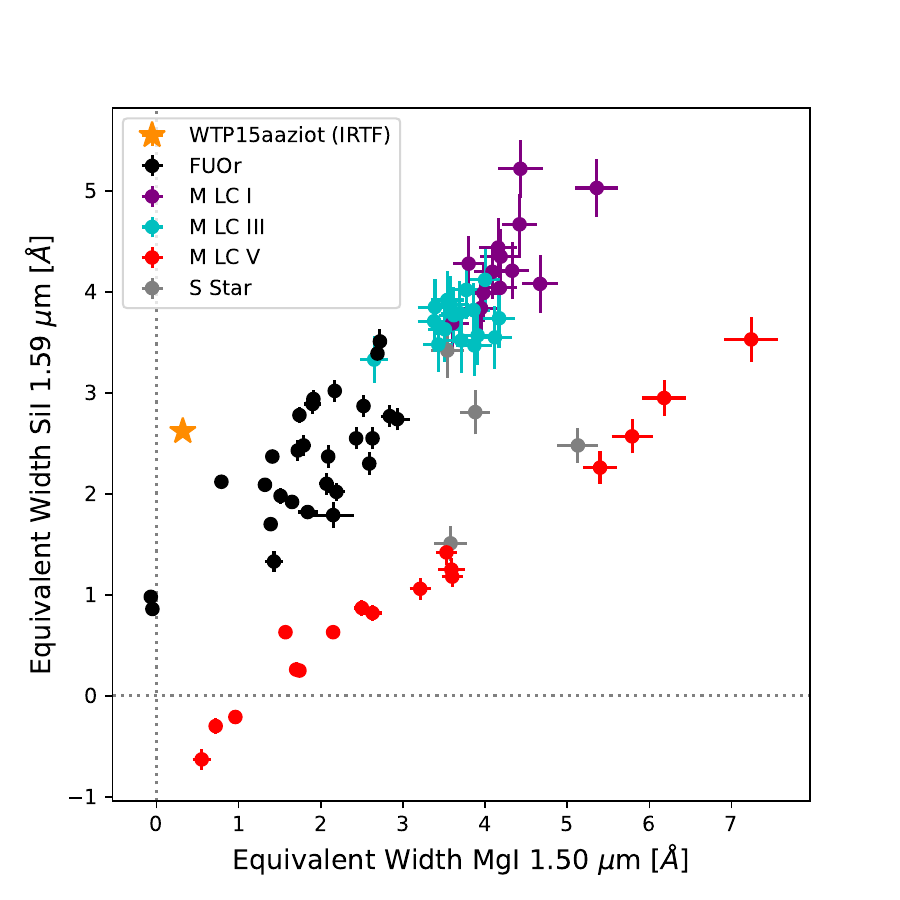} 
    \includegraphics[width=0.8\linewidth]{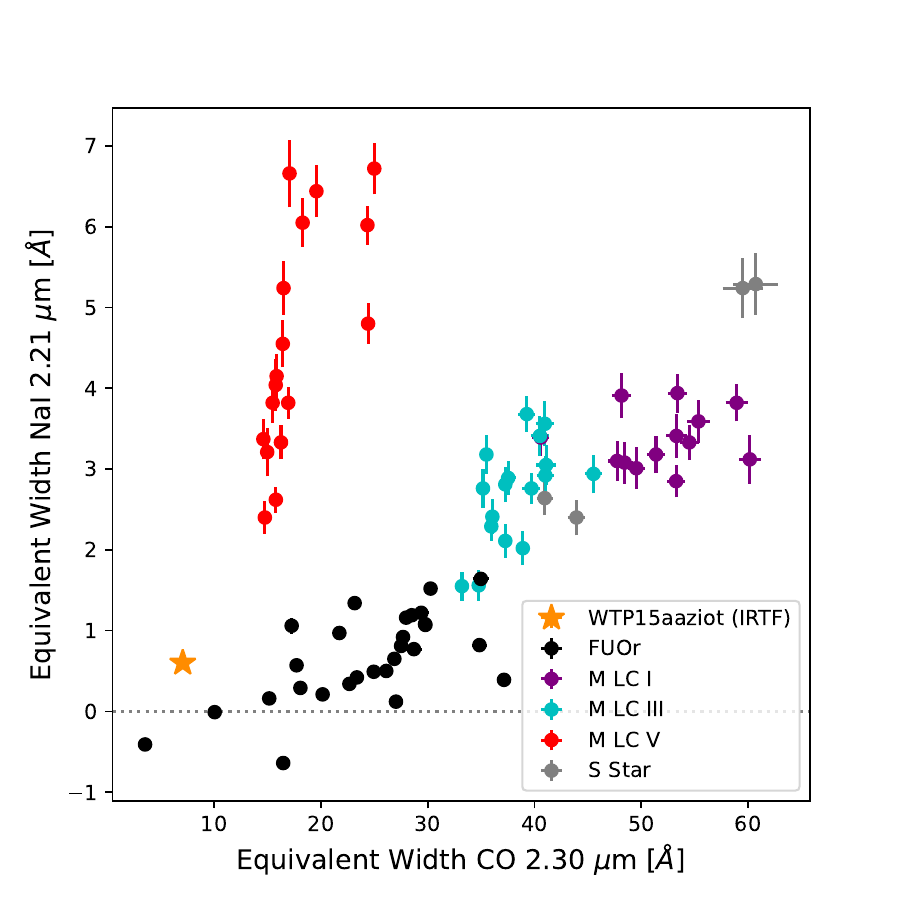} 
    \caption{\fudesig\ (yellow) in two different parameter spaces that were 
    designated by \citet{portnoi2026} as diagnositic of FUOr spectra.
    Although not squarely within the cloud of confirmed FU Ori objects,
    \fudesig\ is closer to this group than to normal dwarfs or giants.} 
    \label{fig:evanp}
\end{figure}

Figure~\ref{fig:irspec} shows the observed and the reddening-corrected (IRTF) spectrum,
along with an order-by-order display in which the prominent lines seen in FUOrs are labelled.
Figure~\ref{fig:evanp} shows a quantitative comparison of line equivalent widths
for FU Ori disks along with the loci populated by giant and dwarf stars.

As first demonstrated by \cite{connelley2010},
\textit{bona fide} FUOrs have K-band spectra with weak \ion{Na}{1} and \ion{Ca}{1} 
and enhanced CO $\delta\nu=2$ series lines, relative to normal stars.
\fudesig\ meets these criteria, with the \ion{Na}{1} and \ion{Ca}{1} line strengths 
similar to the known FUOrs. The CO lines, however, are somewhat weaker than most members of the FUOr class, 
but they are similar in strength to objects like V883 Ori, V1735 Cyg, V1057 Cyg, and V2775 Cyg.
Additional FU Ori spectral diagnostics were developed by \cite{portnoi2026}.
These include strong atomic absorption in \ion{Si}{1} 1.32 and 1.59 $\mu$m, 
and the surface-gravity sensitive \ion{Sr}{2} feature at 1.03 $\mu$m. Also highlighted were
molecular absorption in H$_2$O at 1.34 and 1.74 $\mu$m, 
and the CO $\delta\nu=3$ series (H-band),
with the blended CO$+$FeH 1.62 $\mu$m feature especially prominent.

In all of these diagnostics, \fudesig\ matches the FU Ori sequences of \citet{portnoi2026} quite well.
The differences  may be due to the relatively hotter disk that we find 
for \fudesig\ in our modelling (see \S\ref{sec:model}).
Specifically, the molecules present throughout the YJHK bands 
are somewhat weaker than in most FU Oris. 
There is also especially strong and blueshifted \ion{H}{1} absorption, 
notably in the higher Paschen lines which are unusually broad,
and in Br$\gamma$ 2.16 $\mu$m which is typically not present in FU Ori disks \citep{portnoi2026}.
This indicates a strong and perhaps hotter disk and/or wind than in other FUOrs. 

\fudesig\ also presents classic P Cygni type line profiles in 
the Pa$\beta$ 1.28 $\mu$m and \ion{He}{1} 1.08 $\mu$m lines (Figure~\ref{fig:irspec}), 
These are indicative of a strong wind, and are typical of the FUOr class \citep{connelley2018,portnoi2026}.

Overall, the infrared spectrum of \fudesig\ is both qualitatively and quantitatively similar 
to the FU Ori population.  To further demonstrate this, we used a logistic regression classifier
as implemented in the python \texttt{scikit-learn} package, to assess the suite of equivalent width
measurements employed by \citet{portnoi2026}. We derive that among contaminants such as
M-type dwarfs, M-type giants, M-type supergiants, and S-type stars, the source
has a 73\% probability of being an FU Ori type star, 12\% M dwarf, and $<$10\% other types. 

We thus follow the FU Ori dereddening procedure described in \citep{portnoi2026} to derive an extinction value 
{that approximately flattens the spectrum for plotting purposes} (Figure~\ref{fig:irspec}).
A caveat to this result, however, is that for this particular source
there is a substantial scattered light component that 
dominates in the optical and that still has a significant contribution
into the $H$-band.  Our prefered value of $A_V$ is derived below.

{At high spectral resolution, we have the NIRSPEC H-band data.}
We cross-correlated this spectrum with a reference disk model spectrum, 
following the procedure described in \citet{CarvalhoHillenbrand2026}.
This revealed that the absorption line half-widths of $\sim 80$ km/s 
correspond to a $v_{max} = 148\pm18$ km/s,  
which we adopt as a prior when fitting disk models as described in \S\ref{sec:model}.

\subsubsection{Mid-Infrared Spectrum}

The low-resolution SPHEREx data between $0.7-2.5~\mu$m generally trace the spectral features exhibited in the higher resolution 
IRTF/SPeX spectrum. However, they provide unique information in the $2.5-5.0~\mu$m spectral range,
including broad absorption in the $3.05 ~\mu$m H$_2$O water ice feature.

\cite{connelley2018} correlated the peak optical depth in this feature with source extinction.
Following their procedure to measure the optical depth of the ice absorption, we find $\tau = 0.21$. 
We note, however, that the linear relation between optical depth and $A_V$ described in 
the \cite{connelley2018} text (their Eq. 1) does not match the best-fit shown in their Figure 16. 
Since the relation shown in that figure matches the data well, we used it to visually match 
the measured $\tau$ to an $A_V$ estimate and found $A_V = 13 \pm 0.5$ mag. 

This value is consistent with the extinction derived as part of the accretion disk model fitting 
(\S~\ref{sec:model}) but much higher than both the DIB-derived value and the near-infrared SED,
both of which suffer from scattered light contributions. 

\section{Modelling of Optical to Mid-Infrared SED}
\label{sec:model}

In previous sections we used the spectroscopic data that we acquired for \fudesig\ 
spanning blue optical to mid-infrared wavelengths to analyze spectral features. 
In this section, we use the broad-wavelength spectrophotometry to constrain an accretion disk model.
To do so, we employ the modelling infrastructure described by \citet{carvalho_thesis}.

The accretion disk model is a standard \cite{shakurasunyaev1973} type disk 
with a temperature profile $T(r)\propto r^{-3/4} \left(1- \sqrt{r/R_{inner}} \right)^{1/4}$.
At $r < 1.36 \ R_{inner}$, however,  rather than allowing the temperature to plummet so as to reach $T(R_{inner})=0$ as in the black hole case, 
we instead adopt a constant  
$T(r< 1.36 R_{\rm{inner}}) = T_{max}$, following \citep{kenyon1988}. 
There is no flux from the central star in these models, since the stellar bolometric luminosity 
can be only $\sim 0.5-2~L_\odot$ for young pre-main sequence stars
(estimated at $0.7~L_\odot$ for this source, based on the values of
$R_*$ and $M_*$ derived below), 
whereas the disk luminosity in the model is $>100~L_\odot$.

Similar to the FU Ori source V883 Ori \citep{carvalho2025_v883}, 
the SED of \fudesig\ is broader than -- not only a stellar photosphere -- 
but also the SED that is possible under the assumption of a pure accretion disk. 
The strong blue tail above the flux predicted from the accretion disk
suggests the presence of a substantial amount of scattered light.  
We thus add both Mie scattering and Rayleigh scattering 
components to the standard accretion disk model. 

We also include emission from the outer, passive disk located beyond the outburst region using the modified passive disk model described in \citet{Carvalho2023a}. The dust model has surface height $h$ and flares with radius following $h/r = \eta (r/R_{inner,dust})^\gamma$. The angle of incidence of radiation on the disk surface is given by $\alpha = \arctan\left(\frac{h}{r-R_{inner,dust}} \right) - \arctan\left(\frac{h}{r-R_{active}} \right)$, where $R_{active}$ represents an annulus in the viscous disk from which the irradiation primarily emerges. 
This component dominates the long wavelength flux.
However, it is not included in the initial model in which we fit for just the accretion and scattered light. 
{Procedurally,} we first restrict the fitting to wavelengths $< 1.8~\mu$m, and {and then we} 
add the  necessary passive disk component.  

\begin{figure}[ht] 
    \centering 
    \includegraphics[width=0.9\linewidth, trim = {8cm 0cm 8cm 0cm}]{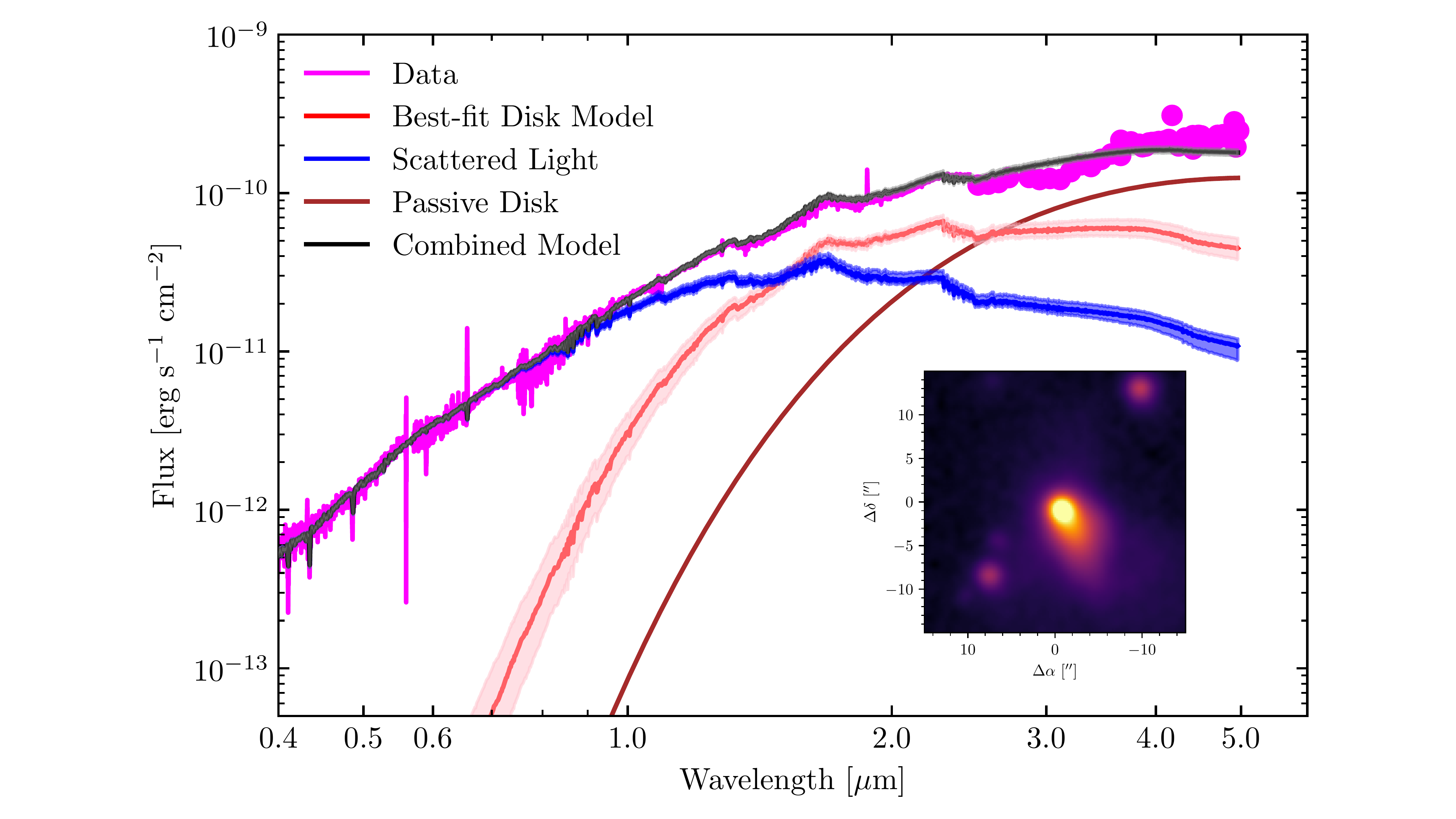} 
    \caption{Disk model including accretion, scattered light, and passive 
    dust components (black) fit to the observed spectral energy distribution (black) of YSO outburst \fudesig.  
    Inset shows a super-resolution ZTF (r-band) image of the post-outburst source. 
    The direct accretion disk emission (red), the scattered light emission (blue), 
    and the outer passive non-outburstingj disk emission (sienna) 
    components are shown,  as is the summed emission (black).  
    A model having only accretion plus scattered light fits the data well between 
    0.4 and 1.8 $\mu$m but underpredicts the observed flux at longer wavelengths,
    necessitating the inclusion of an outer disk component to match
    the $\sim 2-5~\mu$m emission.}
    \label{fig:ascModel}
\end{figure}

We fit the parameters of the inner disk $+$ scattered light model using the \texttt{dynesty} code \citep{SpeagleDynesty2020MNRAS}, which explores the complex
posterior space of these models effectively with dynamic nested sampling. The model parameters we varied were stellar mass ($M_*$), mass accretion rate ($\dot{M}$), disk inner boundary ($R_{inner}$), disk inclination ($i$), line-of-sight extinction to the inner disk ($A_V$), Rayleigh scattering coefficient $f_{Rayleigh}$, Mie scattering coefficient $f_{Mie}$, and extinction to the scattered light component $A_{V}$(scat). The $v_{max} = 148 \pm 18$ km/s inferred from analysis of the NIRSPEC $H$ band spectrum is used as a prior on the
SED fit by requiring that for each sample of $M_*$, $R_{inner}$, and $i$, the value $v_{max} = \sin i\sqrt{GM_*/R_{inner}}$
is drawn from a normal distribution centered at $148$ km/s with a standard deviation of 18 km/s. We also limit the prior distribution of inclination
values to $i>30^\circ$, as is expected for the source to illuminate such a bright nebula. 
We used 100 {live points} and the fit converged within $16000$ total iterations. The sampler ran another $5000$ steps, to fully sample the converged posterior distributions, so we take the first $16000$ to be our ``burn-in''. 

The best-fit parameters are $\log\dot{M} = -3.94^{+0.25}_{-0.22}$ dex $M_\odot$ yr$^{-1}$, $M_* = 0.35^{+0.05}_{-0.04} \ M_\odot$, $R_{inner} = 2.24^{+0.61}_{-0.32} \ R_\odot$, $i = 64.5^{+9}_{-9}$ deg, $A_V = 14.4^{+0.8}_{-0.7}$ mag, $\log f_{Rayleigh} = -4.8^{+1.4}_{-1.4}$, $\log f_{Mie} = -0.78^{+0.03}_{-0.04}$, $A_V$(scat) $= 4.10^{+0.06}_{-0.05}$ mag. For each combination of parameters, it is also possible to compute the $L_{acc}$ and $T_{max}$ of the model using $L_{acc}/L_\odot = GM_*\dot{M}/2R_{inner}$ and $T_{max}/K = \left[(6^6/7^7) \times 3L_{acc}/4\pi\sigma_{SB}R_{inner}^2\right]^{1/4}$. The model, along with 95 percent posterior draws, is shown in Figure \ref{fig:ascModel}, along with a super-resolution image constructed from coadding the many ZTF images of the source in outburst to highlight to bright scattered light nebula it illuminates. 

\begin{figure*}[ht] 
    \centering 
    \includegraphics[trim = {15cm 0cm 15cm 0cm}, width=0.9\textwidth]{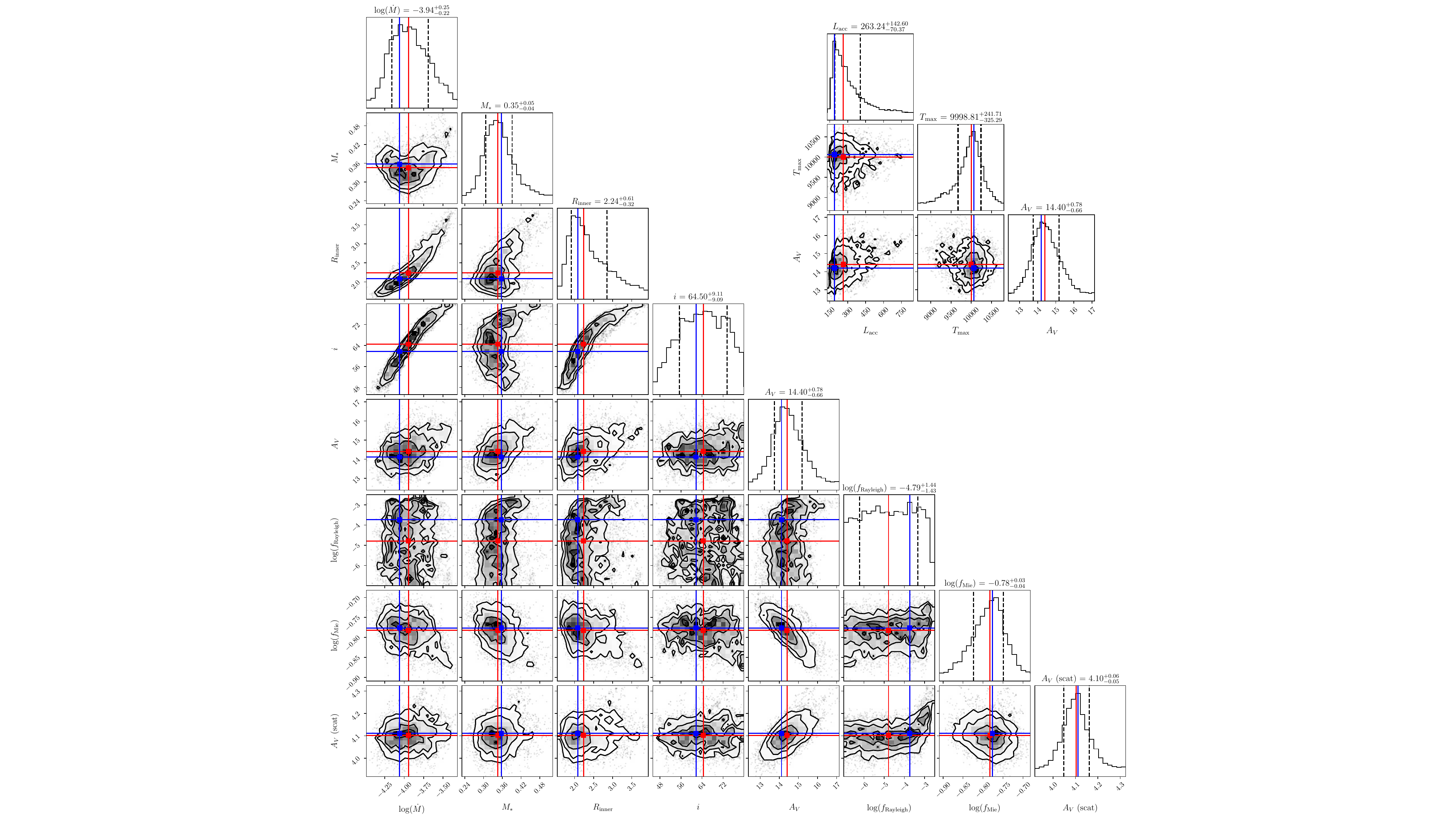} 
    \caption{Fitting results for the combined accretion disk plus scattered light model, in corner plot format.  
    The inset panel shows the constraints on parameters that are more closely tied to observables: total accretion luminosity, maximum disk temperature, and extinction.  The outer panel shows the constraints on physical parameters in the disk model: accretion rate, central (stellar) mass, inner disk (stellar) radius, and disk inclination.} 
    \label{fig:asc}
\end{figure*}

Figure \ref{fig:asc} presents the posterior distributions of the fits in \texttt{corner} \citep{ForemanMackeyCorner2016JOSS} format. The majority of the parameters are well-constrained in the fit, with the exception of the $f_{Rayleigh}$, for which we find an upper limit of $10^{-3}$. The posterior distributions for the $L_{acc}$ and $T_{max}$ values are inset in the \texttt{corner} plot of Figure \ref{fig:asc} and have median values of $L_{acc} = 260^{+140}_{-70} \ L_\odot$ and $T_{max} = 10000^{+240}_{-330}$ K. We provide the best-fit values in Table~\ref{tab:properties}.

{We note that the modelling constraint}
provided by the near-infrared high-dispersion spectrum proved crucial for accurate determination of the source inclination. Fitting the spectrum without the $v_{max} = 148$ km/s constraint produced a face-on inclination below 20$^\circ$. The corresponding luminosity, accretion rate, stellar mass, and radius all differed significantly from the final fit as a result. In particular, the mass-radius relationship favored a higher $M_*$ with a lower $R_{inner}$, suggesting a much more compact star than what we ultimately find.

While we do not fit the passive disk component using the same dynamic nested sampling method, we find that the parameters for the model that best matches the $4-5$ micron region are $R_{inner,dust} = 0.75$ au, a reference height-to-radius ratio of $\eta = 0.1$, and a flaring power-law index ($\gamma$) of 2.0. We also use the 3 innermost annuli of the inner disk, $R_{inner}$, $2~R_{inner}$, and $3~R_{inner}$, rather than only two as \citet{Carvalho2023a} used to fit the spectrum of V960 Mon. 

\section{Summary and Discussion}

\begin{table*}
\centering
\caption{Properties of FUOr-Cep 2310+6135} 
\label{tab:properties}
\begin{tabular}{|crc|}
\hline   
\hline   
                               Variable &                               Value &         Unit \\
\hline   
\multicolumn{3}{|c|}{\bf [Measured Parameters]} \\ 

                Right Ascension (R.A.) &                                         23:10:38.75  & J2000.\\
                Declination   (Dec.) &                                           +61:35:17.7  & J2000.\\

                Radial Velocity ($v_{hel}$) &                                         -55   & km/s \\
\hline   
                Minimum Outburst Amplitude ($\Delta g$)&                              -3.2   & mag \\
                Minimum Outburst Amplitude ($\Delta r$)&                              -4.9 & mag \\
                Minimum Outburst Amplitude ($\Delta J$)&                              -1.9  & mag \\
                Minimum Outburst Amplitude ($\Delta W1$)&                             -6.1 & mag  \\
                Minimum Outburst Amplitude ($\Delta W2$)&                             -5.6 & mag  \\
\hline   
                Lightcurve Peak (MJD) &                                              60720 & d \\
\hline   
\multicolumn{3}{|c|}{\bf [Modelled Parameters]} \\ 
                     Extinction to Inner Disk($A_V$) &                               14.4  & mag\\
         Disk           Inclination (i) &                                            65  & deg\\
         Disk Projected Broadening    ($v_\mathrm{max}$) &                                148 & km/s \\
         Disk  Maximum Temperature ($T_{max}$)&                                       10,000 & K  \\
Disk Accretion Rate (log $\dot{M}$)&                                           -3.94 & dex $M_\odot$ yr$^{-1}$ \\
Disk Accretion Luminosity ($L_{acc}$)&                                             254 & L$_\odot$ \\
         Disk  Inner Radius ($R_{inner}$)&                                        2.2 & R$_\odot$  \\
                Stellar Mass ($M_*$)  &                                            0.35 & $M_\odot$ \\
               Mass Energy Flux ($M_* \dot{M}$)    & $4.0 \times 10^{-5}$ & $M_\odot^2 \ \mathrm{yr}^{-1}$ \\
\hline   
                     Extinction to Scattered Light ($A_V$ (scat)) &                  4.10 & mag\\
                     Mie Scattering Fraction (log $f_{Mie}$) &                    -0.78 & \\
                     Rayleigh Scattering Fraction (log $f_{Rayleigh}$) &         -4.8 & \\
\hline   
\multicolumn{3}{|c|}{\bf [Estimated and Adopted Parameters]} \\ 
                         Distance (d) &                                          2400 & pc   \\
    Progenitor   Temperature     ($T_{eff}$) &                                   3560      & K       \\
    Progenitor   Luminosity      ($L_*$) &                                         0.7  & L$_\odot$\\
    Progenitor   Surface Gravity (log g) &                                     4.0 & dex cm/s$^2$ \\
          Disk Outer Radius ($R_{outer}$)&                                        150 & R$_\odot$\\
\hline   
\hline   
\end{tabular}
\end{table*}

A progenitor source \prog\ experienced a slow-rise brightening in the mid-infrared
(\objir) over more than four years, beginning in 2020. A later and much steeper outburst 
took place on a timescale of months, beginning in late 2024 and
recorded at optical (\objopt) and near-infrared wavelengths. 
The photometric peak of \fudesig\ 
occurred in 2025, February  with the source currently in a high plateau phase of its outburst evolution. 

Morphologically, the lightcurves of \fudesig\ appear similiar to 
other recently announced FU Ori objects. Gaia 20bdk \citep{siwak2025},  
V890 Aur (FUOr-Aur 0544+3330; \citealt{hillenbrand2025}),  and V7995 Sgr (FUOr-Sgr 1816-1951; \citealt{hillenbrand2026}) 
all show precursor shallow rises in the mid-infrared that spanned at 4-5 years 
before their main brightening events commenced.
For V890 Aur, both the optical and near-infrared lightcurves showed similar rising behavior,
whereas for V7995 Sgr the mid-infrared rise began years before the optical rise. 
For \fudesig\ we can not assess the simultaneity or lack thereof of the
multi-wavelength lightcurves, since we have only mid-infrared photometry at earlier times,
and only near-infrared and optical data at later times.

Spectrophotometry of \fudesig\ in the outburst state between 0.3-2.5 $\mu$m shows the expected
multi-temperature spectrum for an accretion disk  and confirm the object as a true FU Ori event.  
\fudesig\ has an F-type photosphere in the optical and an early M-type photosphere in the near-infrared,  
and is thus on the hotter end of the FU Ori $T_{max}$ distribution.
The source also exhibits strong signatures of wind/outflow, including in
$H\alpha$, the \ion{Ca}{2} triplet, and the \ion{He}{1} 10830 triplet lines.

We modelled the source in the framework of a self-luminous accretion disk. 
A scattered light component is also required in order to reproduce the bluer end of the 
spectral energy distribution, and a dust component is needed
to match the observed emission beyond about $2~\mu$m. 
The observed and modelled properties of \fudesig\ are summarized in Table~\ref{tab:properties}.

{The high inclination} that we find for the disk is consistent with the observed bright nebula and explains the large contribution of the scattered light component relative to the direct line-of-sight component in the broadband spectrum. The mass $M_* = 0.35 \ M_\odot$ and radius $R_\mathrm{inner} = 2.24 \ R_\odot$ are consistent with the {stellar} mass-radius combination expected for a 0.5 Myr system age \citep{Baraffe2015}. The accretion rate is higher than typically measured for other FUors, making this one of the most rapidly accreting systems alongside V883 Ori \citep[$\dot{M} = 10^{-3.9} \ M_\odot$ yr$^{-1}$,][]{carvalho2025_v883} and RNO 54 \citep[$\dot{M} = 10^{-3.5} \ M_\odot$ yr$^{-1}$,][]{HillenbrandRNO542023}. The $A_V = 14.4^{+0.8}_{-0.7}$ mag is 1$\sigma$ consistent with the $A_V = 13.5 \pm 0.5$ mag estimated from ice absorption, indicating we are indeed seeing the inner disk through a denser column of material than we view the scattered light component. {The $A_V\mathrm{(scat)} = 4.1$ mag is consistent with the $A_V \sim 4.4$ mag predicted from the Bayestar dust extinction map which characterizes the galactic extinction to the region.}

\fudesig\ joins a number of other recently confirmed FU Ori outbursts with multi-wavelength
lightcurves recorded in the mid-infrared, near-infrared, and optical photometric bands
during the photometric rise to peak brighness.
Compared to other such outbursts that have been well-modelled \citep{carvalho_thesis}, 
\fudesig\ is on the hotter and more luminous end of the distribution, with a correspondingly high accretion rate.  
It is also the only source other then V883 Ori \cite{carvalho2025_v883} 
that has required a substantial scattered light component
in order to explain the shape and flux of the optical spectral energy distribution.
The object is relatively early in its outburst and warrants continued photometric and spectrophotometric monitoring as it evolves.

{\fudesig\ has received the GCVS identifier \citep{samus2017} V1298 Cep.}

\vspace{5mm}
\facilities{NEOWISE, ZTF, Gattini, ATLAS, Hale (TSpec), IRTF (SpeX), Keck:I (LRIS), Keck:I (HIRES), Keck:II(NIRSPEC), SPHEREx}

\begin{acknowledgements}

We are grateful to the entire NEOWISE, Gattini, ZTF, and ATLAS teams for enabling the
time domain photometric data sets used in this work.
We also thank the staffs at the Palomar and the W. M. Keck Observatories for their support
in acquiring the spectroscopic observations.
This work has made use of the CDS, Vizier, SIMBAD, ADS, and IRSA data and information services.

This work was supported by NASA awards \#80NSSC23K0655 and \#80NSSC24K0663.
Some observations were obtained with the Samuel Oschin 48-inch Telescope at the Palomar Observatory 
as part of the Zwicky Transient Facility project which has been partially supported
by the National Science Foundation under Grants AST-1440341 and AST-2034437.
ZTF operations are conducted by COO, IPAC, and UW.
The ZTF forced-photometry service was funded under the Heising–Simons Foundation grant \#12540303. 
D.A. acknowledges financial support from the Spanish Ministry of Science and Innovation (MICINN) under the 2021 Ramón y Cajal program MICINN RYC2021-032609.
\end{acknowledgements}

\bibliography{refs}{}
\bibliographystyle{aasjournal}

\end{document}